\documentclass[11pt]{article}%
\usepackage{amsthm}
\usepackage{amsmath}
\usepackage{hyperref}
\usepackage{amsfonts}
\usepackage{amssymb}
\usepackage{graphicx}
\usepackage{fullpage}
\usepackage{pgf}
\usepackage{tikz}
\usepackage{xy}
\usepackage{ifpdf}
\usepackage{pdfpages}
\usepackage{siunitx}%
\usepackage{enumitem}
\usetikzlibrary{calc,positioning,fit}
\usetikzlibrary{fit,svg.path,positioning}
\newtheorem{theorem}{Theorem}

\newtheorem{claim}[theorem]{Claim}
\newtheorem*{claim*}{Claim}
\newtheorem{protocol}[theorem]{Protocol}

\newtheorem*{corollary*}{Corollary}

\newtheorem{definition}[theorem]{Definition}

\newtheorem{lemma}[theorem]{Lemma}

\usepackage{complexity}
\newclass{\IPBQP}{IP_{BQP}}
\newclass{\IPBQPC}{IP^{\leftrightarrow Q}_{BQP}}
\newclass{\QPIP}{QPIP}
\usepackage{braket}
\usepackage{amsmath}
\DeclareMathOperator{\negl}{negl}
\usepackage{quantikz}

\newcommand{\ketbra}[2][]{%
	\if\relax\detokenize{#1}\relax
	\ket{#2}\!\bra{#2}%
	\else
	\ket{#2}\!\bra{#1}%
	\fi
}
\newcommand{\stLR}{\; \middle| \;}
\newcommand{\wt}{\operatorname{wt}}
\newcommand{\tr}{\operatorname{Tr}}
\newcommand{\abs}[1]{\left| {#1} \right|}

\begin{document}

\title{Interactive proofs with efficient quantum prover for oracle problems}
\author{Samuel Ducharme\thanks{Department of Computer Science, University of Calgary. Email:
samuel.ducharme@ucalgary.ca \\ Most of the work in this paper was made while I was a PhD student at Département d'informatique et de recherche opérationnelle, Université de Montréal.}}
\date{}
\maketitle

\begin{abstract}
There are many known oracle problems that provably separate $\BPP$ and $\BQP$. There are also many kinds of interactive proof systems that have been developed over the last twenty years to make quantum computations done by a $\BQP$ machine verifiable by a $\BPP$ machine. Sadly, none of these techniques trivially relativise to oracle problems. This leads us to the following question: do these oracle problems also admit an interactive proof between a $\BQP$ prover and a $\BPP$ verifier, or is the existence of such an interactive proof provably impossible? We show that the complement of Simon's problem and the Forrelation problem, two of the very few known oracle problems for which the previous question was still unanswered, do admit interactive proofs, under the assumption that the verifier has small and limited quantum capabilities. To do so, we introduce the first ever known interactive proofs in that setting for these problems, as well as their corresponding proofs of security (completeness and soundness).

\end{abstract}

\section{Introduction}
\label{sec:intro}

Over the last few decades, numerous discoveries have been made, deepening our understanding of what quantum computers can and cannot do. Many of these results involve oracles, which are theoretical and often highly artificial devices accessible in a ‘black box’ format, to which we can make queries to obtain information to guide our calculations. The study of the number of queries needed to solve a problem is called query complexity\footnote{See \cite{buhrman2002complexity} for a review of classical query complexity, and \cite{hamoudi2025brief} for a review of quantum query complexity.}.

Among these results, we can mention Deutsch's algorithm (1985) \cite{deutsch1985quantum}, Deutsch-Jozsa's algorithm (1992) \cite{deutsch1992rapid}, Bernstein and Vazirani's \cite{bernstein1993quantum} \textsc{Recursive Fourier Sampling} problem (1993), Simon's \cite{simon1997power} algorithm (1994), Shor's \textsc{Period Finding} problem and algorithm (1994) \cite{shor1994algorithms} which allows efficient factorization and calculation of the discrete logarithm, Grover's algorithm (1996) \cite{grover1996fast} which allows searching for an element in an unsorted database in $O(\sqrt{N})$ and was proven optimal two years earlier by Bennett, Bernstein, Brassard and Vazirani \cite{bennett1997strengths}, the collision problem and the Brassard-H{\o}yer-Tapp algorithm in $O(N^{1/3})$ (1997) \cite{brassard1997quantum}, the \textsc{Glued Trees} problem by Childs, Cleve, Deotto, Farhi, Gutmann and Spielman (2002) \cite{childs2003exponential}, Aaronson's \textsc{Forrelation} problem (2009) \cite{aaronson2010bqp}, and more recently the Yamakawa-Zhandry problem (2022) \cite{yamakawa2024verifiable}.

Although it is still unknown whether the inclusion of $\BPP$ in $\BQP$ is strict or not in the unrelativised world, several of the above results give us strong reasons to believe that it is strict, and that tomorrow's quantum computers could thus be used to perform certain tasks that are beyond the reach of the best classical computers. In recent years, several techniques have been developed to ensure the verifiability of computations made by a remote quantum computer that we do not trust, under various assumptions. These include the famous protocols developed by Broadbent, Fitzsimons and Kashefi based on measurement-based quantum computing (2008) \cite{broadbent2009universal}, by Aharonov, Ben-Or, Eban and Mahadev based on quantum authentication schemes (2008) \cite{aharonov2008interactive} (2017) \cite{aharonov2017interactive}, and by Mahadev based on post-quantum cryptography (2018) \cite{mahadev2018classical}.

Let $\IPBQP$ be the class of decision problems for which there exists an interactive proof between a $\BQP$ prover and a $\BPP$ verifier (i.e., $\IP$, but where the prover is limited to $\BQP$ instead of being computationally unbounded), and $\IPBQPC$ defined similarly, but where the verifier has a small quantum component giving them access to a constant number of qubits and enabling quantum communication\footnote{While the name $\IPBQP$ appears quite often in the literature, the name $\IPBQPC$ is a creation of this author. The names $\QPIP$ and $\QPIP_0$ sometimes appear in the literature to refer to $\IPBQPC$ and $\IPBQP$ respectively, but this author preferred the $\IPBQP$ notation, so he had to invent a matching name for the other class. The ``${\leftrightarrow}Q$" is meant to represent quantum communication being possible between the verifier and the prover}. The work of Broadbent, Fitzsimons and Kashefi, as well as that of Aharonov, Ben-Or, Eban and Mahadev, shows that $\BQP = \IPBQPC$, while that of Mahadev demonstrates that, under a certain cryptographic assumption, $\BQP = \IPBQP$. However, none of these protocols appear to relativise to oracle problems\footnote{And in particular, Mahadev's has recently been shown to be inherently non-relativising, as will be discussed in the next paragraph.}.

In 2021, Aaronson made a list of 12 \textit{big, juicy} (his words) open problems\footnote{Although, as of writing this, almost all of them seem to have been solved in the second half of 2026. Only problem 3 and part of problem 9 seem to still be open.} in quantum query complexity \cite{aaronson2021open}. Of interest here are the following three : 
\begin{enumerate}[start=7]
	\item Does there exist an oracle $A$ such that $\BQP^A \not\subset \IP^A$?
	\item Is there at least an oracle relative to which $\BQP \neq \IPBQP$?
	\item Are the celebrated protocols for blind and verified quantum computation, due to Broadbent et al. \cite{broadbent2009universal}, Aharonov et al. \cite{aharonov2017interactive}, and Mahadev \cite{mahadev2018classical}, inherently non-relativizing?
\end{enumerate}

Recently, much progress has been made on the topic of relativisation of the containment of $\BQP$ in interactive proof classes, starting with a relativising proof of $\BQP \subseteq \MIP$ \cite{aaronson2026relativizing}, and followed by a proof that the \textsc{Forrelation} problem is in neither $\IP$ nor $\IPBQP$ \cite{bouland2026mathsf}. The latter result answers in the affirmative questions 7 and 8, and also part of 9 as Mahadev's protocols are in the $\IPBQP$ setting. However, this result does not translate into the $\IPBQPC$ setting, and therefore the ``Broadbent et al., Aharonov et al." part of Aaronson's question 9 remains wide open. In other words, we do not know if there exists an oracle $A$ such that $\BQP^A \neq \IPBQPC^A$, or if there exists a relativising proof that $\BQP = \IPBQPC$. Note that, for an oracle separation to exist, the oracle must also separate $\BQP$ and $\BPP$. Two of the most prominent such oracles are the complement of Simon's problem (where the ``yes" instances correspond to one-to-one functions) and the \textsc{Forrelation} problem. Many of the other known oracle problems that separate $\BQP$ and $\BPP$ already have trivial $\IPBQP$ and $\IPBQPC$ protocols\footnote{Except for the \textsc{Recursive Fourier Sampling} problem, for which the known protocol \cite{mckague2010interactive} isn't entirely trivial.}.

\subsection{Main results}

In this paper, we introduce the first ever known $\IPBQPC$ protocols for the complement of Simon's problem and for the \textsc{Forrelation} problem. The key ideas behind these protocols are to build upon the pure state verification protocols by Zhu and Hayashi \cite{zhu2019general} to first certify that an appropriate state corresponding to the output of the oracle, generated by the prover, is close enough to what it should be\footnote{It has been brought to the author's attention that similar protocols to certify quantum states have been independently developed in recent years, notably \cite{huang2025certifying} and \cite{gupta2026few}. However, these assume that the verifier knows a full classical description of the quantum state to be verified, which isn't applicable to our case, as the state to be verified depends on the oracle, and knowing a full classical description of it requires an exponential amount of classical oracle calls.}, then run the rest of the circuit using these certified states as inputs, all while using the protocols of \cite{aharonov2017interactive} based on quantum authentication schemes. We then prove the completeness and soundness of these protocols, placing the complement of Simon's problem and \textsc{Forrelation} into $\IPBQPC$, giving us the following two theorems :

\begin{theorem}\label{thm:SimonMain}
	The complement of Simon's problem is in $\IPBQPC$
\end{theorem}

\begin{theorem}\label{thm:ForrelationMain}
	\textsc{Forrelation} is in $\IPBQPC$
\end{theorem}

Since these two problems were some of the very few known strong candidates for oracle separation between $\IPBQPC$ and $\BQP$, our results thus greatly reduce the remaining number of standing candidates, and we make progress towards answering the part of Aaronson's question 9 that was left open. 

Most of this paper is taken and translated from chapters 5 and 6 of the author's PhD thesis \cite{ducharme2026verification}, with the introduction and conclusion being largely rewritten to account for recent related developments.

\section{Preliminaries -- Oracle problems}

We first introduce the two oracle problems of interest.

\subsection{Simon's problem}

We start with Simon's famous problem and his $\BQP$ algorithm. Introduced in 1994, Simon's problem is an oracle problem offering an exponential separation between $\BPP$ and $\BQP$ \cite{simon1997power}, and is the first problem to have been discovered with this property. It is this problem that, in the same year, inspired Shor in the discovery of his famous algorithm \cite{shor1994algorithms}.

To define Simon's problem, we must first define two types of functions $f : \{0, 1\}^n \rightarrow \{0, 1\}^n$.

\begin{definition}[One-to-one function]
	A function $f : \{0, 1\}^n \rightarrow \{0, 1\}^n$ is said to be \emph{one-to-one} if $\forall x, y \in \{0, 1\}^n, f(x) = f(y) \iff x = y$. 
\end{definition}

\begin{definition}[Two-to-one function under Simon's promise]
	A function $f : \{0, 1\}^n \rightarrow \{0, 1\}^n$ is said to be \emph{two-to-one under Simon's promise} if $\exists s \in \{0, 1\}^n, s \neq 0^n, \forall x, y \in \{0, 1\}^n, x \neq y, f(x) = f(y) \iff x = y \oplus s$. The string $s$ is called the \emph{mask} of $f$. For simplicity's sake, throughout this paper, we will refer to this type of function simply as ``\emph{two-to-one}".
\end{definition}

Note that when a function is one-to-one, we say that its mask is $s = 0^n$. In Simon's problem, we have access to an oracle implementing a function $f : \{0, 1\}^n \rightarrow \{0, 1\}^n$, under the promise that it is either one-to-one or two-to-one. The goal is to decide whether $f$ is two-to-one or not. 

\begin{definition}[Simon's problem] Consider the following \textsc{Simon} problem:
	
	\noindent
	\underline{Input}: Function  $f : \{0, 1\}^n \rightarrow \{0, 1\}^n$ given as an oracle, with the promise that $f$ is either one-to-one or two-to-one.
	
	\noindent
	\underline{Output}: \textsc{True} if $f$ is two-to-one, \textsc{False} otherwise.
\end{definition}

The \textsc{Simon} problem defined above is a decision problem. Some authors define a variant where the goal is to return $s$. However, we will focus on the decision variant here, in order to remain consistent with the formalism of our complexity classes. 

On a quantum computer, Simon's problem can be solved by making only a linear number of calls to the oracle of function $f$, using Simon's algorithm. This algorithm consists of executing the following circuit several times, where $U_f$ is the unitary operator that maps $\ket{x}\ket{b}$ to $\ket{x}\ket{f(x)\oplus b}$:


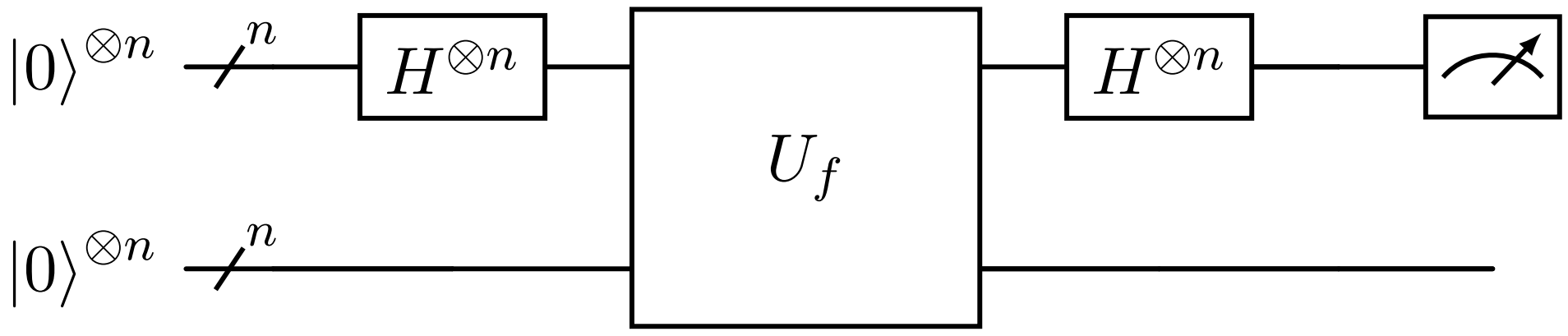
\begin{figure}[!htbp]
	\centering
	\scalebox{1.4}{
		\begin{quantikz}
			\lstick{$\ket{0}^{\otimes n}$} & \qwbundle{n} & \gate{H^{\otimes n}}
			& \gate[wires=2][2cm]{U_f} & \gate{H^{\otimes n}} & \qw  & \meter{} \\
			\lstick{$\ket{0}^{\otimes n}$} & \qwbundle{n}  & \qw
			&                            & \qw                 & \qw  & \qw
		\end{quantikz}
	}
	\caption{Simon's algorithm circuit}
	\label{fig:simon circuit}
\end{figure}

\noindent
This circuit essentially amounts to calling $U_f$ on $$\frac{1}{\sqrt{2^n}}\sum_{x \in \{0, 1\}^n} \ket{x}\ket {0^n}$$ to obtain $$\ket{\Psi^f} = \frac{1}{\sqrt{2^n}}\sum_{x \in \{0, 1\}^n} \ket{x}\ket{f(x)}$$ and then measuring the qubits of the input register in the diagonal basis. The result of this measurement will be correlated with $s$, as indicated by the following theorem:

\begin{theorem} \label{thm:SimonOutput}
	Let $z \in \{0, 1\}^n$ be the result of measuring the first $n$ qubits at the output of the previous circuit, and let $s$ be the mask of the function $f$ ($s = 0^n$ when $f$ is one-to-one). Then $z$ is random and uniformly distributed among values such that $z\cdot s = 0$.
\end{theorem}

A call to the circuit will give us a $z$, which we can use to calculate $s$. Individually, a single $z$ does not give us much information about $s$. However, with several linearly independent $z$s, we can construct a system of linear equations for which $s$ will always be one of the solutions. With $k$ linearly independent values of $z$, the system of equations will have $2^{n-k}$ possible solutions. Also note that the trivial solution $0^n$ will always be a solution to the system. If the function is two-to-one, then with $n-1$ linearly independent values, the system will only admit two solutions: $0^n$ and $s$. Also note that, in the case of a two-to-one function, it is impossible to have $n$ linearly independent values of $z$, because such a system would only admit a single solution, but any system must admit solution $0^n$ and solution $s$, which here are distinct. However, when $f$ is one-to-one, then $s=0^n$ and it is possible to obtain $n$ linearly independent equations for which the only solution will be $0$, since the circuit essentially calculates a random and uniform $z$ among $\{0, 1\}^n$.

These remarks give rise to the following algorithm, which consists of repeating the circuit until $n-1$ linearly independent values of $z$ are obtained, then solving the system and checking whether its non-trivial solution (let us call it $s'$) is the mask $s$ by looking for a collision (the simplest would be $f(0)$ and $f(s')$). If this is the case, then $f$ is two-to-one; otherwise $f$ is one-to-one. However, when getting a new $z$, since they are sampled uniformly at random among those for which $z\cdot s = 0$, we have no guarantee that they will be linearly independent from the others. We may need to repeat the circuit more than the minimum $n-1$ times to get $n-1$ linearly independent $z$. Luckily, we won't need to repeat too much, since it can be shown that $n+1$ repetitions are enough to achieve the desired probability of success.

\begin{theorem}\label{thm:simon77}
	Let $T$ be the number of iterations of Simon's algorithm before obtaining $n-1$ linearly independent strings. Then $\Pr[T \leq n+1] \geq 0.77 - \negl(n)$.
\end{theorem}

It is also known that Simon's problem isn't solvable by a $\BPP$ machine :

\begin{theorem}\label{thm:SimonOmegaClassique}
	Any classical probabilistic algorithm requires $\Omega(\sqrt{2^n})$ calls to the oracle of $f$ to solve Simon's problem with a good probability of success.
\end{theorem}

We will not prove these theorems here, but similar results can be found in \cite{de2019quantum}.

\subsection{Simon's problem in the interactive setting}

Let us now turn our attention to the verifier-prover context. Although a classical computer cannot efficiently solve Simon's problem, could a quantum prover convince a classical verifier that a function is two-to-one or one-to-one? First, note that Simon's problem, which we defined as a decision problem where true instances correspond to two-to-one functions, is in NP. Indeed, a verifier only needs to be given an $s \neq 0^n$, then verify that $f(0^n) = f(s)$ to be convinced that f is two-to-one. Furthermore, via Simon's algorithm, we know that the prover can compute $s$ with computing power limited to $\BQP$ (unlike the basic model of $\NP$, which allows a prover with unlimited computing power). Thus, a single message from the prover to the verifier is sufficient. 

As for the complement of Simon's problem, i.e., the decision problem where true instances correspond to one-to-one functions, the situation is quite different. This problem does not seem to be in $\NP$, nor even in $\MA$. Indeed, when the function is one-to-one, a prover (whether $\BQP$ or unbounded) may well tell the verifier, ``I searched for $s$, and I found that $s=0^n$", but this is of no help to the verifier, who is essentially left to decide for himself whether $f$ is one-to-one or not, which we know he cannot do in $\BPP$. With interaction, the situation changes. It is quite simple to place the complement of Simon's problem in $\AM$. One way to do this would be via a private-coin protocol where the verifier randomly chooses some values $x_1, x_2, ..., x_k \in \{0, 1\}^n$, calls the oracle of $f$ on these values, then sends $f(x_1), f(x_2), ..., f(x_k)$ to the prover, asking them to find the $x_i$. When the function is one-to-one, there is only one correct answer, but when the function is two-to-one, there are two possibilities for each $f(x_i)$. A cheating prover who tries to make the verifier believe that the function is one-to-one when it is actually two-to-one will have a probability of $1/2^k$ of correctly inverting $f$ on all values, and will, therefore, be caught by the verifier with a high probability of success. Another possible $\AM$ protocol would be to use Goldwasser and Sipser's approximate counting \cite{goldwasser1986private} to certify a lower bound on the size of the image of $f$. Let $C = \{y \in \{0, 1\}^n \;|\; \exists x, f(x) = y\}$. $|C| = 2^n$ when $f$ is one-to-one, and $|C| = 2^{n-1}$ when $f$ is two-to-one. This fairly large gap allows us to apply $\AM$ \textit{approximate counting}. However, these two $\AM$ protocols assume that the prover has unlimited computing power, and there seems to be no way to adapt them to a prover limited by $\BQP$. 

It therefore looks like there is no trivial way for a $\BQP$ prover to convince a $\BPP$ verifier that a given function is one-to-one.

\subsection{Forrelation}

We now present the \textsc{Forrelation} problem, an oracle problem introduced by Aaronson in 2009 \cite{aaronson2010bqp}, initially under the name \textsc{Fourier Checking}. This oracle problem separates $\BQP$ from $\BPP$, and this separation is essentially optimal \cite{aaronson2015forrelation}. Indeed, \textsc{Forrelation} can be solved with a constant number of calls to the quantum oracle, but requires an exponential number of calls to the classical oracle. Aaronson introduced this problem in the hope of separating $\BQP$ from $\PH$, but did not quite succeed. A few years later, in 2018, Raz and Tal succeeded in finding an oracle that separates $\BQP$ from $\PH$ by introducing a variant of \textsc{Forrelation} \cite{raz2022oracle}. In 2026, \textsc{Forrelation} was used by Bouland, Huang, Natarajan, Shalit and Tal to separate $\BQP$ and $\IPBQP$ \cite{bouland2026mathsf}.

\textsc{Forrelation} is a problem involving two functions $f, g : \{0, 1\}^n \rightarrow \{-1,1\}$. We will access it quantumly via oracles $U_f, U_g \in U(\mathcal{H}_n)$ such that for all $x \in \{0, 1\}^n$, $U_f\ket{x} = f(x)\ket{x}$ and $U_g \ket{x} = g(x)\ket{x}$. Our goal will be to estimate the amount of correlation between $f$ and the Fourier transform on $(\mathbb{Z}_2)^n$ of $g$, via the following coefficient: 

$$\Phi_{f,g} = \frac{1}{2^{3n/2}} \sum_{x \in \{0, 1\}^n}\sum_{y \in \{0, 1\}^n} f(x)(-1)^{x\cdot y} g(y).$$

It can be shown that $-1 \leq \Phi_{f,g} \leq 1$. When $\Phi_{f,g}$ is close to 1, and therefore $f$ is close to being the Fourier transform of $g$, we say that $f$ and $g$ are correlated. If $f$ and $g$ are chosen randomly and uniformly, then $\Phi_{f,g}$ will be close to $0$ with a very high probability. Whether or not $f$ and $g$ are correlated is a very global property of functions, which typically only becomes apparent by making an exponential number of calls to the oracles of $f$ and $g$ in $n$. The \textsc{Forrelation} problem will be to distinguish correlated functions from randomly chosen functions, which we will define more formally as follows: 

\begin{definition}[Forrelation] Consider the following \textsc{Forrelation} problem:
	
	\noindent
	\underline{Input}: Functions  $f,g : \{0, 1\}^n \rightarrow \{-1,1\}$ given as oracles, with the promise that either $\Phi_{f,g} \geq \frac{3}{5}$ or $\abs{\Phi_{f,g}} \leq \frac{1}{100}$.
	
	\noindent
	\underline{Output} : \textsc{True} when $\Phi_{f,g} \geq \frac{3}{5}$, \textsc{False} otherwise.
\end{definition}

It may seem strange to have put an absolute value in the non-forrelated case, but not in the forrelated case. The absolute value in the non-forrelated case allows us to encompass almost all randomly chosen functions $f, g$. In the forrelated case, the absence of an absolute value is due to a technicality: there is a quantum algorithm that can solve \textsc{Forrelation} with only one call to the oracle, but it requires this assumption. If we had an absolute value, the best known algorithm would require two calls instead. Also note that the functions $f$ and $g$ could have been defined on $\{0, 1\}^n \rightarrow \{0, 1\} $ (and we would replace $f(x)$ and $g(y)$ in the definition of $\Phi_{f,g}$ with $(-1)^{f(x)}$ and $(-1)^{g(y)}$). This choice is arbitrary, but it simplifies the notation somewhat.

We give a $\BQP$ algorithm for \textsc{Forrelation}, discovered by Aaronson and Ambainis \cite{aaronson2015forrelation}, that only makes a single call to the oracle\footnote{Unlike the original and more intuitive algorithm for \textsc{Forrelation}, which makes two sequential oracle calls.}. The idea is very similar to a $\mathrm{SWAP}$ test \cite{buhrman2001quantum}, but it will be modified to have only one call to the oracle. To do this, we will need to combine $U_f$ and $U_g$ into a single operation. Let $U_{f,g} \in U(\mathcal{H}_{n+1})$ such that for all $x \in \{0, 1\}^n$, $$U_{f,g}\ket{0}\ket{x} = f(x)\ket{0}\ket{x} \text{ and } U_{f,g}\ket{1}\ket{x} = g(x)\ket{1}\ket{x}.$$
We then consider the following circuit: 

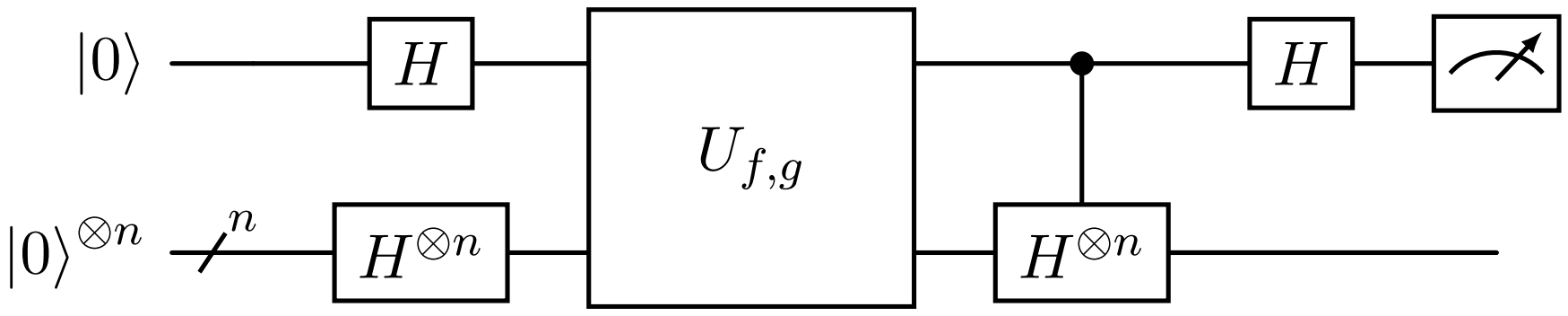
\begin{figure}[h]
	\centering
	\scalebox{1.2}{
		\begin{quantikz}
			\lstick{$\ket{0}$} &  & \gate{H} & \gate[wires=2][2cm]{U_{f,g}} & \ctrl{1} & \gate{H} & \meter{} \\
			\lstick{$\ket{0}^{\otimes n}$} & \qwbundle{n}  & \gate{H^{\otimes n}} &        & \gate{H^{\otimes n}}    & \qw                 & \qw
		\end{quantikz}
	}
	\caption{Circuit of the $\mathrm{SWAP}$ test algorithm for \textsc{Forrelation}}
	\label{fig:Forrelation_circuit2}
\end{figure}

This circuit will allow us to distinguish between functions that are forrelated and functions that are not, in only one call to the oracle $U_{f,g}$. Let's look at what this circuit does. Let 
$$\ket{\Psi^f} = \frac{1}{\sqrt{2^n}}\sum_{x \in \{0, 1\}^n} f(x)\ket{x}, \quad \quad \ket{\Psi^g} = \frac{1}{\sqrt{2^n}}\sum_{x \in \{0, 1\}^n} g(x)\ket {x} $$ and $$\ket{\hat{\Psi}^g} = H^{\otimes n} \ket{\Psi^g} = \frac{1}{2^n}\sum_{x \in \{0, 1\}^n}\sum_{y \in \{0, 1\}^n} g(x)(-1)^{x \cdot y}\ket{y}.$$

\noindent
We can see that circuit \ref{fig:Forrelation_circuit2} produces, right after the call to $U_{f,g}$, the state $$\ket{\Psi^{f,g}} = \frac{1}{\sqrt{2}}\left(\ket{0}\ket{\Psi^f} + \ket{1}\ket{\Psi^g}\right),$$
and then right after the controlled Hadamard gates, the state $$\ket{\hat{\Psi}^{f,g}} = \frac{1}{\sqrt{2}}\left(\ket{0}\ket{\Psi^f} + \ket{1}\ket{\hat{\Psi}^g}\right).$$

It is possible to prove the following claim: 
\begin{claim}\label{claim:probaAlgoForrelation2}
	The measurement in the diagonal basis made at the end of the circuit in Figure \ref{fig:Forrelation_circuit2} gives $\ket{+}$ with probability $$\frac{1+\Phi_{f,g}}{2}.$$
\end{claim}

The proof of this claim is in appendix \ref{sec:appendixProofForrelation}. Because of the gap in the value of $\Phi_{f,g}$ between the forrelated case and the non-forrelated case, this can give rise to a $\BQP$ algorithm. To get a decent gap between the actual probability of success and failure, we will do an algorithm that systematically rejects with probability $\frac{1}{4}$, and will run the above circuit and accept/reject based on its value with probability $\frac{3}{4}$. It is also known that \textsc{Forrelation} isn't solvable by a $\BPP$ machine :

\begin{theorem}\label{thm:forrelationClassique}
	Any classical probabilistic algorithm requires $\tilde{\Omega}(\sqrt{2^n})$ oracle calls to solve \textsc{Forrelation} with a high probability of success.
\end{theorem}

The proof of theorem \ref{thm:forrelationClassique} can be found in \cite{aaronson2015forrelation}.

\section{Preliminaries -- Verification of delegated quantum computations in the unrelativised world}\label{sec:aharonov}

There are many known ways to verify delegated quantum computations in the unrelativised world. Here, we will briefly describe the works of Aharonov, Ben-Or, Eban and Mahadev \cite{aharonov2017interactive}, which we will use later on in our protocols for oracle problems\footnote{But that isn't the only known technique that could be used. Notably, those of Broadbent, Fitzsimons and Kashefi, based on the measurement-based quantum computing model \cite{broadbent2009universal}, would work. However, they are less intuitive and straightforward to use, so we will prefer the QAS-based results.}. 

Here, we assume that the verifier is mostly classical, but has access to a small and limited quantum computer (with no quantum memory, and a number of qubits constant in the size of the input) and can exchange qubits with the prover. The idea will be to use a quantum authentication scheme (QAS) \cite{barnum2002authentication} to encode qubits, which will protect them from malicious actions done by the prover. To compute a circuit $U$ on input $\ket{0^n}$, the verifier first prepares and sends each qubit one by one, authenticating them using a QAS with a secret key for each qubit. This QAS will involve adding an ancillary system of $e$ qubits in the state $\ket{0}^{\otimes e}$, where $e$ will depend on some security parameter $\epsilon$ (but is constant in the size of the input), and applying some operation on the joint system. These extra qubits are also sent to the prover. Then, for each gate $U_i$ in the circuit, which we may assume acts on at most 2 qubits, the verifier will ask the prover to get these two qubits back (as well as each of the $e$ extra qubits used for authentication). The verifier then decodes the qubits, verifies them (by measuring the ancillary systems, and making sure his measurement results were all 0s), applies $U_i$ on the raw qubits, then re-authenticates them and sends them back to the prover. 

With an appropriate QAS, it is possible to have a complete and sound verification protocol. Note that, in the above protocol, the prover doesn't know what the gates in $U$ are, but can still learn where they are placed. We can easily modify it so that the prover knows nothing about $U$, except for a bound on its size. Putting it all together, we get the following theorem:

\begin{theorem}[Adapted from \cite{aharonov2017interactive}]\label{thm:verifQASCliffordSecurity}
	For $0 < \epsilon < 1$ and $\gamma < 1-\epsilon$, the protocol described above for a circuit $U$ that outputs the wrong answer with probability $\leq \gamma$ has a completeness of $1-\gamma$ and a soundness of $\gamma + \epsilon$. Furthermore, the protocol is \textit{blind}, meaning the prover learns nothing about the computation being done, except a bound on the size of $U$.
\end{theorem}

\section{Protocol for the complement of Simon's problem}\label{sec:protSimon}

In this section, we will first give what we call a pure-state verification protocol for the state $\ket{\Psi^f}$, between a $\BQP$ prover and a $\BQP$ verifier, but where the verifier only has access to $f$ as a classical oracle (whereas the prover has a quantum oracle). In it, the prover is seen as an untrusted source of $\ket{\Psi^f}$. Using results from \cite{zhu2019general}, we will be able to show that the states sent by the prover have high fidelity with $\ket{\Psi^f}$. Then, we will convert this protocol into an $\IPBQPC$ protocol, by moving the simple (non-oracle) quantum operations done by the verifier over to the prover's side, using known techniques for delegating quantum computations.

The idea of the pure state verification protocol will be the following. On a given quantum state $\rho$ of $2n$ qubits (which is assumed to be the pure state $\ket{\Psi^f}$, if the prover is honest), the verifier will first select a random position $i \in \{1, ..., n\}$. Then, he will measure all $n-1$ qubits of the first register of $\rho$, except for the $i$-th one, in the computational basis. Let's call his measurement results $x_1...x_{i-1}x_{i+1}...x_n \in \{0, 1\}^{n-1}$. Let $a = x_1...x_{i-1}0x_{i+1}...x_n \in \{0, 1\}^n $, and $e_i \in \{0, 1\}^n$ be the $n$-bit string where all bits are zeros but the $i$-th. If $\rho$ was indeed $\ket{\Psi^f}$, then the resulting state after measurements (on all $2n$ qubits) would now be 
$$\ket{\Psi^f_{i,a}} = \frac{1}{\sqrt{2}}(\ket{a}\ket{f(a)} + \ket{a \oplus e_i}\ket{f(a \oplus e_i)}).$$

The verifier will then perform the measurement $\left\{ \ketbra{\Psi^f_{i,a}}, I^{\otimes 2n}-\ketbra{\Psi^f_{i,a}}  \right\}$ on these $2n$ qubits. Note that, given $a, a\oplus e_i, f(a)$ and $f(a\oplus e_i)$, a classical description of the circuit that implements this measurement is easy to compute classically. Following the measurement, the verifier will refuse if he gets the measurement result $I^{\otimes 2n}-\ketbra{\Psi^f_{i,a}}$. By repeating this procedure multiple times, and never refusing, the verifier will get increasingly confident that the states given to him by the prover were $\ket{\Psi^f}$. 

To get one ``good" state and to avoid attacks where the prover could prepare states that are part of a larger entangled state, the verifier will ask the prover for some number of copies of $\ket{\Psi^f}$, let's say $m+1$ (for our purpose, $m \in O(n^3)$ is enough), and will randomly perform the procedure described above on all but one of them, keeping the last one for himself. This gives the following protocol : 

\begin{protocol}[Pure state verification for $\ket{\Psi^f}$ with a $\BQP$ verifier and classical oracle]\label{prot:verifSimon1}
	\phantom{ganon}
	\begin{enumerate}
		\item $\mathcal{P}$ sends $N+1$ copies of $\ket{\Psi^f}$ to $\mathcal{V}$.
		\item $\mathcal{V}$ uniformly chooses $j' \in_{R} \{1, 2, ..., N+1\}$.
		\item $\mathcal{V}$ runs the following steps, for $1 \leq j \leq N+1$, $j \neq j'$:
		\begin{enumerate}
			\item $\mathcal{V}$ uniformly chooses $i \in_{R} \{1, ..., n\}$ and measures in the computational basis all qubits of the first register of the $j$-th copy of $\ket{\Psi^f}$ except for the $i$-th. Let $x_1...x_{i-1}x_{i+1}...x_n \in \{0, 1\}^{n-1}$ be his measurement results. Let $a = x_1...x_{i-1}0x_{i+1}...x_n \in \{0, 1\}^n$.
			\item $\mathcal{V}$ calls his classical oracle of $f$ on $a$ and on $a \oplus e_i$ and receives $f(a)$ and $f(a \oplus e_i)$, granting him the complete classical description of the state $\ket{\Psi^f_{i,a}}$.
			\item $\mathcal{V}$ performs the measurement $\left\{ \ketbra{\Psi^f_{i,a}}, I^{\otimes 2n}-\ketbra{\Psi^f_{i,a}}  \right\}$ on both registers of the $j$-th copy of $\ket{\Psi^f}$ (including on already measured qubits). If he obtains the measurement result corresponding to $I^{\otimes 2n}-\ketbra{\Psi^f_{i,a}}$, he refuses.
		\end{enumerate}
		\item $\mathcal{V}$ accepts and keeps the $j'$-th copy of $\ket{\Psi^f}$.
	\end{enumerate}
	
\end{protocol}

We will now give a protocol for the complement of Simon's problem between a $\BQP$ prover and a $\BPP$ verifier, using QAS-based protocols from \cite{aharonov2017interactive} described in section \ref{sec:aharonov}. The idea will be to have the prover generate multiple copies of $\ket{\Psi^f}$, which will be sent, one qubit at a time, for authentication, and then sent back to the prover. Then, the verifier will randomly select some to be used to complete the circuit of Simon's algorithm on them (everything after the oracle call in figure \ref{fig:simon circuit}), and some to be verified in a similar way as to what was done in protocol \ref{prot:verifSimon1}.

To make verification easier (and due to a technicality in the proof for soundness), we will have the verifier make all of his random position choices right at the start, and he'll measure what he can from the first registers of the copies of $\ket{\Psi^f}$ before he authenticates them. This will allow him to know the entirety of the circuits he needs to apply to perform the $\left\{ \ketbra{\Psi^f_{i,a}}, I^{\otimes 2n}-\ketbra{\Psi^f_{i,a}} \right\}$ measurements. Thus, after the authentication is done, we can see all of what remains to be done as one large, well-defined circuit $U$ made out of a polynomial (in $n$) number of 1 or 2 qubit gates (which includes both completing Simon's algorithm on some qubits and the measurements à la protocol \ref{prot:verifSimon1} on the other). 

Also, since Simon's algorithm requires $n+1$ copies of $\ket{\Psi^f}$, to simplify the soundness proof, we will modify the pure state verification protocol idea so that the state that an honest prover acts as a source of is $\ket{\Psi^f}^{\otimes n+1}$ for which we will keep one copy at random, instead of $\ket{\Psi^f}$ for which we would keep $n+1$ copies at random. This decision likely doesn't actually change anything, but it does simplify the proof. 

\begin{protocol}[Protocol between a quantum prover and a classical verifier for the complement of Simon's problem]\label{prot:verifSimon3}
	\phantom{ganon}
	\begin{enumerate}
		\item $\mathcal{P}$ prepares $N+1$ copies of $\ket{\Psi^f}^{\otimes n+1}$.
		\item $\mathcal{V}$ uniformly chooses $j' \in_{R} \{1, 2, ..., N+1\}$, and positions $i_{j,k} \in_{R} \{1, ..., n\}$ for $1 \leq j \leq N+1$, $j \neq j'$ and $1 \leq k \leq n+1$, keeping these choices secret.
		\item For all $(j, k)$, where $1 \leq j \leq N+1$ and $1 \leq k \leq n+1$:
		\begin{enumerate}
			\item $\mathcal{P}$ sends to $\mathcal{V}$, one by one, all $2n$ qubits of the $k$-th copy of $\ket{\Psi^f}$ taken from the $j$-th block of $\ket{\Psi^f}^{\otimes n+1}$.
			\item If $j = j'$, then $\mathcal{V}$ uses an appropriate QAS to encode the qubits, and sends them back to $\mathcal{P}$. Then, they interact using the protocol described in section \ref{sec:aharonov} to blindly perform the second half of the circuit of Simon's algorithm, using these qubits as inputs. $\mathcal{V}$ stores the measurement result of the first register $z_k \in \{0, 1\}^n$.
			\item If $j \neq j'$ :
			\begin{enumerate}
				\item Let $i = i_{j,k}$. $\mathcal{V}$ measures in the computational basis all qubits of the first register except for the $i$-th. He then uses an appropriate QAS to encode the qubits (both the ones that got measured, and those that didn't), and sends them back to $\mathcal{P}$.
				\item Let $x_1...x_{i-1}x_{i+1}...x_n \in \{0, 1\}^{n-1}$ be $\mathcal{V}$'s measurement results from the last step. Let $a = x_1...x_{i-1}0x_{i+1}...x_n \in \{0, 1\}^n$ (these are kept secret from $\mathcal{P}$).
				\item $\mathcal{V}$ calls his classical oracle of $f$ on $a$ and on $a \oplus e_i$ and receives $f(a)$ and $f(a \oplus e_i)$, granting him the complete classical description of the state $\ket{\Psi^f_{i,a}}$.
				\item $\mathcal{V}$ and $\mathcal{P}$ interact using the protocol described in section \ref{sec:aharonov} to blindly perform the measurement $$\left\{ \ketbra{\Psi^f_{i,a}}, I^{\otimes 2n}-\ketbra{\Psi^f_{i,a}}  \right\}$$ on both registers of the current copy of $\ket{\Psi^f}$ (including on already measured qubits). If $\mathcal{V}$ obtains the measurement result corresponding to $I^{\otimes 2n}-\ketbra{\Psi^f_{i,a}}$, he refuses.
			\end{enumerate}
			
		\end{enumerate}
		\item Let $Z = \{z_1, ..., z_{n+1}\}$ be the measurement results obtained by $\mathcal{V}$. If there is a subset of $Z$ that has $n-1$ linearly independent entries, then $\mathcal{V}$ solves this system to get the unique non-zero $s' \in \{0, 1\}^n$. If no such subset exists, $V$ rejects.
		\item $\mathcal{V}$ calls his classical oracle for $f$ on $0^n$ and $s'$, and accepts if and only if $f(0^n) \neq f(s')$.
	\end{enumerate}
	
\end{protocol}

\begin{claim}\label{claim:SimonCompleteness}
	On an input size $n$ and using the QAS protocol described in section \ref{sec:aharonov} with security parameter $\epsilon$, Protocol \ref{prot:verifSimon3} with $N = 4n^3$ has a completeness at least negligibly close to 0.77.
\end{claim}
The proof of claim \ref{claim:SimonCompleteness} is quite straightforward. If the prover behaves honestly, then the verifier can never refuse in protocol \ref{prot:verifSimon3}, unless he was unlucky and $Z$ failed to contain $n-1$ linearly independent strings. However, as stated in \ref{thm:simon77}, getting at least $n-1$ linearly independent strings happens with probability at least negligibly close to 0.77.

\section{Soundness of Protocol \ref{prot:verifSimon3}}

The soundness proof is a bit more involved. First, we will need the two following claims : 

\begin{claim}\label{claim:SimonFidelity1}
	Let $N = 4n^3$ and $\rho_{j'}$ be the state kept by the verifier when he does not reject in protocol \ref{prot:verifSimon1}. Then, for every joint state of the $N+1$ systems provided by the prover for which the probability $p_{pass}$ of passing all tests is such that $p_{pass} \geq \frac{1}{n}$, we have $\bra{\Psi^f} \rho_{j'} \ket{\Psi^f} \geq 1 - \frac{1}{4n}$.
\end{claim}

\begin{claim}\label{claim:probaSimonFidelite}
	Let $\rho$ be a state of $2n$ qubits such that $\bra{\Psi^f}\rho\ket{\Psi^f} = p$. Let $z \in \{0, 1\}^n$ be the measurement result of the first $n$ qubits of $\rho$ in the diagonal basis. Then $\Pr[z \cdot s = 0] \geq p$.
\end{claim}

The complete proofs of claims \ref{claim:SimonFidelity1} and \ref{claim:probaSimonFidelite} can be found in appendix \ref{sec:appendixProofSimon}. The proof of claim \ref{claim:SimonFidelity1} involves using theorems and techniques developed by Zhu and Hayashi \cite{zhu2019general}. To apply these theorems, we must first express the action performed by one iteration of our protocol \ref{prot:verifSimon1} (one turn of the loop on $j$) in the form of an operator $\Omega^f = \sum_{i}p_i E^f_i$, where one iteration corresponds to applying $\{E^f_i, I^{\otimes 2n} -E^f_i\}$ with probability $p_i$ and where the $E^f_i$ are such that $E^f_i\ket{\Psi^f} = \ket{\Psi^f}$. Let $i$ be the random choice made by the verifier in the protocol. The measurement operations can all be seen as the application of a $\{E^f_i, I^{\otimes 2n}-E^f_i\}$, where $$E^f_i = \sum_{\substack{a \in \{0, 1\}\\a_i=0}^{n}} \ketbra{\Psi^f_{i,a}}$$
By the construction of our protocol, we do indeed have that $E^f_i\ket{\Psi^f} = \ket{\Psi^f}$. Since each position $i$ has a probability of $1/n$ of being chosen, we can express the verification operator representing an iteration of our protocol as follows: $$\Omega^f = \frac{1}{n} \sum_{i=1}^{n} \sum_{\substack{a \in \{0, 1\}\\a_i=0}^{n}} \ketbra{\Psi^f_{i,a}}$$

The main theorem we need from \cite{zhu2019general} is the following :

\begin{theorem}[adapted from \cite{zhu2019general}]\label{thm:ZhuHayashi}
	Let $0 < \delta \leq 1$. Given a pure state verification protocol for state $\ket{\Psi}$, which on $N+1$ states provided by the prover will apply a verification strategy $\Omega = \sum_{i} p_i E_i$ on $N$ of them, and keep the last one, $\rho_{j'}$, which is chosen at random, and where this $\Omega$ is such that $E_i \ket{\Psi} = \ket{\Psi}$ and its spectral gap (the difference between its largest and second-largest eigenvalue) is $0 < \nu(\Omega) \leq 1$. Let $p_{pass}$ be the probability that all $N$ tests pass. If $p_{pass} \geq \delta$, then 
	$$\bra{\Psi} \rho_{j'} \ket{\Psi} \geq 1 - \frac{1-\delta}{N\nu(\Omega)\delta}$$
\end{theorem}

The proof of claim \ref{claim:SimonFidelity1} thus follows by using theorem \ref{thm:ZhuHayashi} and plugging in the spectral gap of $\Omega^f$, which we can show is $\frac{1}{n}$, using $N = 4n^3$ and $\delta = \frac{1}{n}$. Since this theorem only gives us the fidelity bound for one quantum state that the verifier keeps, but we need $n+1$ of those for Simon's algorithm, we will actually need to consider a pure state verification protocol that uses copies of $\ket{\Psi^f}^{\otimes n+1}$, and uses the test operator $\Omega^{\otimes n+1}$. We will be able to apply theorem \ref{thm:ZhuHayashi} on $\Omega^{\otimes n+1}$ without much issue, since it can easily be shown that its spectral gap is also $\frac{1}{n}$. This is why it was done like this in protocol \ref{prot:verifSimon3}. Using this idea, we will be able to show that the fidelity bound we get from \ref{claim:SimonFidelity1}, using $N+1$ copies of $\ket{\Psi^f}$, also holds on each single $2n$ qubits register taken from a $\ket{\Psi^f}^{\otimes n+1}$ when using $N+1$ copies of $\ket{\Psi^f}^{\otimes n+1}$.

The proof of claim \ref{claim:probaSimonFidelite} is a bit more straightforward. We start by proving a lemma of a similar result but where $\rho$ is a pure state, and the fidelity is replaced by the square of the norm. That proof isn't very hard. Then, we make use of that lemma to generalize to mixed states. 

Finally, we can now prove the soundness theorem: 

\begin{theorem}\label{thm:protSimonSoundness}
	On an input size $n$ and using the QAS protocol described in section \ref{sec:aharonov} with security parameter $\epsilon$, Protocol \ref{prot:verifSimon3} with $N = 4n^3$ has a soundness of $\frac{1}{4} + \frac{1}{\poly(n)} + \epsilon$.
\end{theorem}
\begin{proof}
	We will first ignore the layer of complexity that the use of the QAS protocol adds, and we will for now assume that when the verifier interacts with the prover to have operations be made using that protocol, that the prover acts honestly and no errors occur (we will come back to this later at the end of the proof). 
	
	Let $p_{pass}$ be the probability that tests of the pure state verification pass. By claim \ref{claim:SimonFidelity1}\footnote{To be more rigorous, we should actually use lemma \ref{thm:Simon2_fidelity}, which involves running the pure state verification protocol on an $\ket{\Psi^f}^{\otimes n+1}$ instead of $\ket{\Psi^f}$.}, if $p_{pass} \geq 1/n$, then the verifier will have states of $2n$ qubits (say $\rho_i$, for $1 \leq i \leq n+1$) for which $\bra{\Psi^f} \rho_i \ket{\Psi^f} \geq 1 - \frac{1}{4n}$. These are the states that will be used in the protocol to generate the set $Z$. Claim \ref{claim:probaSimonFidelite} tells us that completing Simon's circuit on a state $\rho$ such that $\bra{\Psi^f} \rho \ket{\Psi^f} = p$ gives us a probability of obtaining a $z$ such that $z\cdot s = 0$ of at least $p$. 
	
	As a reminder, in the complement of Simon's problem, true instances correspond to one-to-one functions. To prove soundness, we therefore seek to calculate the probability that the verifier accepts a false instance, i.e., a two-to-one function (and therefore, when $s \neq 0^n$). The only way for the verifier to accept when $f$ is two-to-one would be if he measured at least one $z$ such that $z \cdot s = 1$. We will therefore seek to evaluate the probability of this occurring. Let us first assume that we do indeed have $\rho_i$ such that $\bra{\Psi^f} \rho_i \ket{\Psi^f} \geq 1 - \frac{1}{4n}$. Let $z_i$ be the $z$ we obtain from $\rho_i$. Then 
	\begingroup
	\allowdisplaybreaks
	\begin{align}
		& \Pr\left[\mathcal{V} \text{ accepts a } f \text{ two-to-one} \stLR \forall j \bra{\Psi^f} \rho_j \ket{\Psi^f} \geq 1 - \frac{1}{4n}\right] \\
		\leq & \Pr\left[\bigvee_{i=1}^{n+1} \left(z_i \cdot s = 1 \stLR \forall j \bra{\Psi^f} \rho_j \ket{\Psi^f} \geq 1 - \frac{1}{4n} \right)\right] \\
		\leq& \sum_{i=1}^{n+1}\Pr\left[z_i \cdot s = 1\stLR \forall j \bra{\Psi^f} \rho_j \ket{\Psi^f} \geq 1 - \frac{1}{4n}\right]  \label{line:boole}\\
		\leq& \sum_{i=1}^{n+1}\frac{1}{4n} \label{line:probaThmVerif}\\
		=& \frac{n+1}{4n}, 
	\end{align}
	\endgroup
	
	where line \ref{line:boole} comes from Boole's inequality, which we have used here, since obtaining a $z_i$ such that $z_i \cdot s = 1$ is not necessarily independent from one $i$ to another (the $\rho_i$ could all be entangled with one another), and where line \ref{line:probaThmVerif} follows from claim \ref{claim:probaSimonFidelite}.
	
	The bound we have just obtained, which assumes a fidelity bound on the $\rho_j$, is valid when $p_{pass} \geq 1/n$. In that case, since the verifier accepting the function first required all tests to pass, we have that 
	
	\begin{align*}
		\Pr\left[\mathcal{V} \text{ accepts a two-to-one $f$}\right] & = p_{pass}\Pr\left[\mathcal{V} \text{ accepts a two-to-one $f$} \;|\; \text{all tests passed}\right]\\
		& \leq \frac{n+1}{4n}\\
	\end{align*}
	
	In the remaining case where $p_{pass} < 1/n$, we have $\Pr\left[\mathcal{V} \text{ accepts a two-to-one $f$}\right] \leq p_{pass} < 1/n$. By combining both, we have that, in all cases
	
	$$\Pr\left[\mathcal{V} \text{ accepts a two-to-one $f$}\right] \leq \max\left\{\frac{n+1}{4n}, \frac{1}{n}\right\} \leq \frac{1}{4} + \frac{1}{\poly(n)}$$
	
	Now, let's consider what happens when we use the QAS verification protocol. Theorem \ref{thm:verifQASCliffordSecurity} essentially tells us that, when used to implement a circuit $U$ which has a probability of error of $\leq \gamma$, the QAS-based protocol gives us a probability of error of $\leq \gamma + \epsilon$. Here, by considering the circuit $U$ to be what was detailed in the discussion above protocol \ref{prot:verifSimon3}, and for which we have just already evaluated the probability of error (when implemented honestly), regardless of what states the prover could have initially prepared, to be $\leq \frac{1}{4} + \frac{1}{\poly(n)}$, then we can take $\gamma \leq \frac{1}{4} + \frac{1}{\poly(n)}$. Once the states have been authenticated by the verifier, the prover no longer has control over them, and any attempt at tampering becomes potentially detectable by the QAS protocol (and is part of the $+\epsilon$). 
	
	Combining all of this, we therefore have a soundness of $\frac{1}{4} + \frac{1}{\poly(n)} + \epsilon$.
\end{proof}

\noindent
We now have our first main result : 
\begin{corollary*}[Theorem~\ref{thm:SimonMain}]
	The complement of Simon's problem is in $\IPBQPC$
\end{corollary*}
Note that claim \ref{claim:probaSimonFidelite}, which we used in the proof for soundness, only gives us the probability that the $z$ are such that $z \cdot s = 0$. It does not give us any information about the distribution of these $z$, which may not be uniform (unlike in Simon's algorithm, where it is). However, in the proof we have just given, this was not a problem. All that matters is that the verifier only obtains $z$ such that $z \cdot s = 0$, regardless of the value of $z$. In our protocol, a dishonest prover will not be able to use a non-uniform distribution of these $z$ to his advantage. Indeed, if the distribution means that we cannot obtain $(n-1)$ linearly independent $z$, this will only cause the verifier to reject the proof. Also, when $f$ is a two-to-one function, any set of $(n-1)$ linearly independent $z$ such that $z \cdot s = 0$ will cause the verifier to reject, regardless of their distribution. The only way a verifier can accept a two-to-one function is when at least one of the $z$ is such that $z \cdot s = 1$.

\section{Protocol for Forrelation}\label{sec:verifForrelation}

In this section, we give a verification protocol between a $\BQP$ prover and a $\BPP$ verifier for $\textsc{Forrelation}$. This protocol will be very similar to the one given for the complement of Simon's problem, in section \ref{sec:protSimon}. 

The idea will be to first create a pure state verification protocol for the state $\ket{\Psi^{f,g}}$. This is an $n+1$ qubit state. The verifier randomly chooses $1 \leq i \leq n+1$, then measures the qubits of the state at the $n$ other positions in the computational basis. Note that if $i = 1$, it is the control qubit that is not measured, while if $i > 1$, the control qubit is measured and one of the $n$ qubits on which $f$ and $g$ were applied has not been measured. Let $x' = x_1 ... x_{i-1} x_{i+1} ... x_{n+1} \in \{0, 1\}^n$ be the result of the measurement. Let $a \in \{0, 1\}^n$ such that 
$$
a =
\begin{cases}
	x' & \text{if } i = 1 \\
	x_2...x_{i-1}0x_{i+1}...x_{n+1} & \text{if } i > 1
\end{cases}
$$
and let $e_i \in \{0, 1\}^n$ be the string of $n$ bits where all bits are 0 except the $i$-th. Following the measurement, we can say that the resulting state (on the system of $n+1$ qubits) is 
$$
\ket{\Psi^{f,g}_{i,x'}} = 
\begin{cases}
	\frac{1}{\sqrt{2}}\left(f(a)\ket{0}\ket{a} + g(a)\ket{1}\ket{a}\right) & \text{if } i = 1 \\
	\frac{1}{\sqrt{2}} \left( f(a)\ket{0}\ket{a} + f(a\oplus e_{i-1})\ket{0}\ket{a \oplus e_{i-1}}\right) & \text{if } i > 1 \text{ and } x_1 = 0\\
	\frac{1}{\sqrt{2}} \left( g(a)\ket{1}\ket{a} + g(a\oplus e_{i-1})\ket{1}\ket{a \oplus e_{i-1}}\right) & \text{if } i > 1 \text{ and } x_1 = 1\\
\end{cases}
$$

In all cases, the verifier will be able to obtain a complete description of $\ket{\Psi^{f,g}_{i,x'}}$ by making only two calls to the oracles. Following these calls, the verifier performs the measurement $\left\{\ketbra{\Psi^{f,g}_{i,x'}}, I^{\otimes n+1} - \ketbra{\Psi^{f,g}_{i,x'}}\right\}$ and rejects when observing the result $I^{\otimes n+1} - \ketbra{\Psi^{f,g}_{i,x'}}$. Note that this measurement can be performed by a quantum circuit of polynomial size, the description of which can be computed efficiently and classically by the verifier given the information he has. We therefore have the following protocol:

\begin{protocol}[Pure state verification for $\ket{\Psi^{f,g}}$ with a $\BQP$ verifier and classical oracle]\label{prot:verifForrelation1}
	\phantom{ganon}
	\begin{enumerate}
		\item $\mathcal{P}$ sends $N+1$ copies of $\ket{\Psi^{f,g}}$ to $\mathcal{V}$.
		\item $\mathcal{V}$ uniformly chooses $j' \in_{R} \{1, 2, ..., N+1\}$.
		\item $\mathcal{V}$ runs the following steps, for $1 \leq j \leq N+1$, $j \neq j'$:
		\begin{enumerate}
			\item $\mathcal{V}$ uniformly chooses $i \in_{R} \{1, ..., n+1\}$ and measures in the computational basis all $n+1$ qubits of the $j$-th copy of $\ket{\Psi^{f,g}}$ except for the $i$-th. Let $x_1...x_{i-1}x_{i+1}...x_{n+1} \in \{0, 1\}^{n}$ be his measurement results. 
			
			\item If $i = 1$, let $a = x_1...x_{i-1}x_{i+1}...x_{n+1} \in \{0, 1\}^n$. $\mathcal{V}$ will call the oracle of $f$ and $g$ to know $f(a)$ and $g(a)$.
			
			\item If $i \neq 1$ and $x_1 = 0$, let $a = x_2...x_{i-1}0x_{i+1}...x_{n+1} \in \{0, 1\}^n$. $\mathcal{V}$ will call the oracle of $f$ on $a$ and $a \oplus e_{i-1}$ to know $f(a)$ and $f(a \oplus e_{i-1})$.
			
			\item If $i \neq 1$ and $x_1 = 1$, let $a = x_2...x_{i-1}0x_{i+1}...x_{n+1} \in \{0, 1\}^n$. $\mathcal{V}$ will call the oracle of $g$ on $a$ and $a \oplus e_{i-1}$ to know $g(a)$ and $g(a \oplus e_{i-1})$.
			
			\item Now that his two oracle calls are made, $\mathcal{V}$ has the complete classical description of the state $\ket{\Psi^{f,g}_{i,x'}}$. He performs the measurement $\left\{\ketbra{\Psi^{f,g}_{i,x'}}, I^{\otimes n+1} - \ketbra{\Psi^{f,g}_{i,x'}}\right\}$ on the system of all $n+1$ qubits of the $j$-th copy of $\ket{\Psi^{f,g}}$ (including on already measured qubits). If he obtains the result $I^{\otimes n+1} - \ketbra{\Psi^{f,g}_{i,x'}}$, he refuses.
		\end{enumerate}
		\item $\mathcal{V}$ accepts and keeps the $j'$-th copy of $\ket{\Psi^{f,g}}$.
	\end{enumerate}
	
\end{protocol}

To make a verification protocol between a $\BQP$ prover and a $\BPP$ verifier (with limited quantum capabilities), we use the same ideas as in section \ref{sec:protSimon}. That is, we adapt protocol \ref{prot:verifForrelation1} by using interaction and QAS to have the prover blindly perform most of the operations, and we use the state the verifier kept to complete the $\BQP$ algorithm for \textsc{Forrelation} on it. Here, it is actually a bit easier, since to solve the \textsc{Forrelation} problem, we only need to make one call to the circuit (unlike the $n+1$ needed for Simon). We also need to have the verifier make all computational basis measurements at first, during the authentication phase, for the same reasons described previously for Simon's. 

\begin{protocol}[Protocol between a quantum prover and a classical verifier for \textsc{Forrelation}]\label{prot:verifForrelation2}
	\phantom{}
	\begin{enumerate}
		\item $\mathcal{P}$ prepares $N+1$ copies of $\ket{\Psi^{f, g}}$.
		\item $\mathcal{V}$ uniformly chooses $j' \in_{R} \{1, 2, ..., N+1\}$, and positions $i_{j} \in_{R} \{1, ..., n+1\}$ for $1 \leq j \leq N+1$, $j \neq j'$, keeping these choices secret.
		\item For all $j$, where $1 \leq j \leq N+1$ :
		\begin{enumerate}
			\item $\mathcal{P}$ sends to $\mathcal{V}$, one by one, all $n+1$ qubits of the $j$-th copy of $\ket{\Psi^{f,g}}$.
			\item If $j = j'$, then $\mathcal{V}$ uses an appropriate QAS to encode the qubits, and sends them back to $\mathcal{P}$. Then, they interact using the protocol described in section \ref{sec:aharonov} to blindly perform the second half of the algorithm for Forrelation (based on the circuit of figure \ref{fig:Forrelation_circuit2}), using these qubits as inputs. $\mathcal{V}$ stores the measurement result $d \in \{0, 1\}$ made on the first qubit at the end of the circuit.
			\item If $j \neq j'$ :
			\begin{enumerate}
				\item Let $i = i_{j}$. $\mathcal{V}$ measures in the computational basis all qubits except for the $i$-th. He then uses an appropriate QAS to encode the qubits (both the ones that got measured, and the remaining one that didn't), and sends them back to $\mathcal{P}$.
				\item Let $x' = x_1...x_{i-1}x_{i+1}...x_{n+1} \in \{0, 1\}^{n}$ be $\mathcal{V}$'s measurement results from the last step (these are kept secret from $\mathcal{P}$). 
				\item If $i = 1$, let $a = x_2...x_{n+1} \in \{0, 1\}^n$.   $\mathcal{V}$ calls his classical oracles of $f$ and $g$ on $a$ and receives $f(a)$ and $g(a)$.
				
				\item If $i \neq 1$ and $x_1 = 0$, let $a = x_2...x_{i-1}0x_{i+1}...x_{n+1} \in \{0, 1\}^n$.   $\mathcal{V}$ calls his classical oracle of $f$ on $a$ and $a \oplus e_{i-1}$ to know $f(a)$ and $f(a \oplus e_{i-1})$.
				
				\item If $i \neq 1$ and $x_1 = 1$, let $a = x_2...x_{i-1}0x_{i+1}...x_{n+1} \in \{0, 1\}^n$.   $\mathcal{V}$ calls his classical oracle of $g$ on $a$ and $a \oplus e_{i-1}$ to know $g(a)$ and $g(a \oplus e_{i-1})$.

				\item Now that his two oracle calls are made, $\mathcal{V}$ has the complete classical description of the state $\ket{\Psi^{f,g}_{i,x'}}$. $\mathcal{V}$ and $\mathcal{P}$ interact using the protocol described in section \ref{sec:aharonov} to blindly perform the measurement $\left\{\ketbra{\Psi^{f,g}_{i,x'}}, I^{\otimes n+1} - \ketbra{\Psi^{f,g}_{i,x'}}\right\}$ on the system of all $n+1$ qubits of the $j$-th copy of $\ket{\Psi^{f,g}}$ (including on already measured qubits). If he obtains the measurement result corresponding to $I^{\otimes n+1} - \ketbra{\Psi^{f,g}_{i,x'}}$, he refuses.
			\end{enumerate}
			
		\end{enumerate}
		\item $\mathcal{V}$ generates a random bit $b = 0$ with probability $3/4$ and $1$ with probability $1/4$.
		\item $\mathcal{V}$ accepts if $b = 0$ and $d = 0$, otherwise he refuses.
	\end{enumerate}
	
\end{protocol}

Similarly to protocol \ref{prot:verifSimon3}, proving the completeness of protocol \ref{prot:verifForrelation2} is quite straightforward, and the proof will be omitted here :
\begin{claim}
	On an input size $n$ and using the QAS protocol described in section \ref{sec:aharonov} with security parameter $\epsilon$, the verification protocol for \textsc{Forrelation} with $N = (n+1)^4$ has a completeness of $0.6$.
\end{claim}

\section{Soundness of Protocol \ref{prot:verifForrelation2}}

The soundness proof for protocol \ref{prot:verifForrelation2} is also quite similar in spirit to that of protocol \ref{prot:verifSimon3}. We first need the two following claims :

\begin{claim}\label{claim:fidelityForrelation}
	Let $N = (n+1)^4$ and $\rho_{j'}$ be the state kept by the verifier when he does not reject  in the verification protocol of section \ref{sec:verifForrelation}. Then, for every joint state of the $N+1$ systems provided by the prover for which the probability $p_{pass}$ of passing all tests is such that $p_{pass}\geq \frac{1}{n}$, we have $\bra{\Psi^{f,g}} \rho_{j'} \ket{\Psi^{f,g}} \geq 1 - \frac{1}{n^2}$.
\end{claim}

\begin{claim}\label{claim:probaFidelityForrelation}
	Let $\rho_{j'}$ be such that $\bra{\Psi^{f,g}} \rho_{j'} \ket{\Psi^{f,g}} \geq 1 - \frac{1}{n^2}$. Then, the probability that the verifier measures a $\ket{+}$ when he continues the circuit in Figure \ref{fig:Forrelation_circuit2} is bounded as follows:
	$$\Pr[\mathcal{V} \text{ measures } \ket{+} \text{ from } \rho_{j'}] \leq \frac{1+\Phi_{f,g}}{2} + \frac{1}{\poly(n)} $$
\end{claim}

The proofs of both claims are in appendix \ref{sec:appendixProofForrelation}. The proof of claim \ref{claim:fidelityForrelation} follows by applying theorem \ref{thm:ZhuHayashi} using the test operator $$\Omega^{f,g} = \frac{1}{n+1} \sum_{i=1}^{n+1} \sum_{x' \in \{0, 1\}^n} \ketbra{\Psi^{f,g}_{i,x'}},$$
for which we need to first find the spectral gap. The proof of claim \ref{claim:probaFidelityForrelation} involves converting our fidelity bound into a bound on the trace distance, and then using properties of the trace distance together with claim \ref{claim:probaAlgoForrelation2}.

With both of these claims, we may now prove the soundness of the verification protocol for \textsc{Forrelation}: 

\begin{theorem}
	On an input size $n$ and using the QAS protocol described in section \ref{sec:aharonov} with security parameter $\epsilon$, the verification protocol for \textsc{Forrelation} with $N = (n+1)^4$ has a soundness of $0.4 + \frac{1}{\poly(n)} + \epsilon$.
\end{theorem}
\begin{proof}
	
	Let's first assume that the prover never cheats during the QAS verification protocol. Soundness follows directly from combining claims \ref{claim:fidelityForrelation} and \ref{claim:probaFidelityForrelation},  as well as the fact that the algorithm for \textsc{Forrelation} that used the circuit in figure \ref{fig:Forrelation_circuit2} only called the circuit with probability $\frac{3}{4}$, and systematically rejected it with probability $\frac{1}{4}$. Thus, using the same arguments as we did in the proof of theorem \ref{thm:protSimonSoundness} \textit{mutatis mutandis}, the probability that the verifier accepts is $$\leq \frac{3}{4}\left(\frac{1+\Phi_{f,g}}{2}\right) + \frac{1}{\poly(n)}. $$ When $f$ and $g$ are not forrelated, $\abs{\Phi_{f,g}} \leq \frac{1}{100}$. The probability that the verifier accepts on unforrelated $f$ and $g$ is therefore $\leq 0.4 + \frac{1}{\poly(n)}$ 
	
	Now, let's consider what happens when we use the QAS verification protocol. Similar to what we did in the proof of theorem \ref{thm:protSimonSoundness}, we may directly use theorem \ref{thm:verifQASCliffordSecurity} which tells us that, when used to implement a circuit $U$ which has a probability of error of $\leq \gamma$, the QAS-based protocol gives us a probability of error of $\leq \gamma + \epsilon$. Here, we have $\gamma \leq 0.4 + \frac{1}{\poly(n)}$, and thus we get a soundness of $\leq 0.4 + \frac{1}{\poly(n)} + \epsilon$. 
\end{proof}

\noindent
We now have our second main result : 
\begin{corollary*}[Theorem~\ref{thm:ForrelationMain}]
	\textsc{Forrelation} is in $\IPBQPC$
.\end{corollary*}

\section{Conclusion and open questions}

We gave the first ever $\IPBQPC$ protocols for both the complement of Simon's problem and the \textsc{Forrelation} problem. These results show that these two problems don't separate $\BQP$ and $\IPBQPC$. Interestingly, \textsc{Forrelation} was the problem used to separate $\BQP$ and $\IPBQP$ \cite{bouland2026mathsf}. Now that we have considerably reduced the number of remaining open candidates for oracle separation, this gives us better insight as to whether or not such an oracle separation is possible. This work thus makes progress toward solving one of the few still-open questions that Aaronson considered to be \textit{big, juicy} problems in quantum query complexity\footnote{Namely, problem 9, that asked (in part) if the protocols from \cite{broadbent2009universal} and \cite{aharonov2017interactive} are inherently non-relativising.} in 2021 \cite{aaronson2021open}.

Our results also seem like they could likely be generalized to any $\BQP$ problems that have quantum polynomial-time algorithms in which all oracle calls are made in \textit{parallel} (which was the case for Simon's problem and \textsc{Forrelation}). Therefore, it would seem like an oracle separation between $\BQP$ and $\IPBQPC$, if it exists, would require a $\BQP$ problem in which the quantum algorithm's oracle calls (on fundamentally quantum states) always need to be made \textit{sequentially}, ultimately needing to give the outputs of some oracle calls as inputs to other oracle calls. Such known oracle problems that could be good candidates for oracle separation would be the $k$-fold \textsc{Forrelation} (a $k$-function generalization of \textsc{Forrelation} \cite{aaronson2015forrelation}), and an appropriate decision-problem variant of the \textsc{Glued Trees} problem \cite{childs2003exponential}.

As a sanity check, we will also comment here on why our protocols are fundamentally $\IPBQPC$ and cannot be converted into the $\IPBQP$ setting using the verification protocols of Mahadev\footnote{As it would otherwise contradict the results of \cite{bouland2026mathsf} stating that \textsc{Forrelation} isn't in $\IPBQP$.} \cite{mahadev2018classical}. The main reason why Mahadev's protocols cannot be used here is because they ultimately work by doing a reduction from a circuit that is known in its entirety in the very beginning of the protocol, which is made out of small quantum gates, and which takes $\ket{0^n}$ as an input (for a different input, the circuit must be modified to include the state preparation of this input from $\ket{0^n}$). However, our $\IPBQPC$ protocols do not meet these criteria. The input to the circuit to be delegated is not $\ket{0^n}$ nor can it be generated unitarily from $\ket{0^n}$ by a circuit known to the verifier, as it is provided by the prover, which he himself generates using his oracle. Also, the circuit to be applied depends on the results of calls to the verifier's classical oracle, which, in turn, depends on measurements made on the quantum input, and therefore the description of the entire circuit is not known from the outset. Since Mahadev's protocols don't allow for an authentication phase, we cannot circumvent the problem as we did for our protocols.

\section{Acknowledgments}

I want to thank my PhD supervisor Gilles Brassard for his support and for the numerous discussions we've had over the years. I also thank colleagues with whom I discussed this work, notably Rémi Ligez. I thank the members of my thesis jury, Gilles Brassard, Louis Salvail, Frédéric Dupuis and Dave Touchette, for their inputs and corrections regarding my thesis, from which the content of this paper is derived. I also thank Robin Milosz.

\section{AI usage disclosure}
The main results and ideas of this paper are human-made and happened over the years as the author was doing his PhD. Various ChatGPT models from 3.5 to 5.2 were used to discuss ideas, search the literature and help with \LaTeX. ChatGPT 6 Astra was used to keep the author updated with progress that happened in the gap year between when the author submitted the first version of his thesis to when he made this version of the paper, and to check for typos. DeepL was used to assist in translation from French to English of parts of the author's PhD thesis that make up this paper.

\bibliographystyle{plain}
\bibliography{paper}

\appendix

\section{Proofs of claims \ref{claim:SimonFidelity1} and \ref{claim:probaSimonFidelite}}\label{sec:appendixProofSimon}

\subsection{Proof of claim \ref{claim:SimonFidelity1}}

To prove claim \ref{claim:SimonFidelity1}, we mostly need to apply theorem \ref{thm:ZhuHayashi}. For this, we first need the eigenvalues of $\Omega^f$.

\begin{lemma}[Eigenvalues of $\Omega^f$]\label{lemma:EigenvaluesOmegaSimon}
	The eigenvalues of $\Omega^f$ are: 
	\begin{align*}
		&1-\frac{k}{n}, \textit{ with multiplicity } \binom{n}{k} \text{ for } 0 \leq k < n, \textit{ and}\\
		& 0, \textit{ with multiplicity } 4^n-2^n+1.
	\end{align*}
\end{lemma}
\begin{proof}
	We first note, from the way $\Omega^f$ is constructed, that at least $4^n - 2^n$ of the eigenvalues are $0$. Indeed, $\Omega^f$ is constructed from a sum of $\ketbra{\Psi^f_{i,a}}$, and these same $\ketbra{\Psi^f_{i,a}}$ are very sparse matrices with non-zero elements only at positions corresponding to $\ket{x}\ket{f(x)}$. In doing so, all $4^n - 2^n$ rows and columns of $\Omega^f$ at positions corresponding to $\ket{x}\ket{y}$ for $y \neq f(x)$ will be filled with 0, and will generate the eigenvalue $0$ with corresponding multiplicity. To calculate the nontrivial eigenvalues of $\Omega^f$, we will reduce $\Omega^f$ to a matrix of smaller dimensions. To do this, we apply $U_f^{\dagger}$ to $\Omega^f$: 
	
	$$U_f^{\dagger} \Omega^f U_f = \frac{1}{n} \sum_{i=1}^{n} \sum_{\substack{a \in \{0, 1\}\\a_i=0}^{n}} U_f^{\dagger} \ketbra{\Psi^f_{i,a}}U_f$$
	
	\noindent
	Since $\ket{\Psi^f_{i, a}} = \frac{1}{\sqrt{2}}(\ket{a}\ket{f(a)} + \ket{a \oplus e_i}\ket{f(a \oplus e_i)})$, it follows that $$U_f^{\dagger}\ket{\Psi^f_{i, a}} = \frac{1}{\sqrt{2}}(\ket{a}\ket{0^n} + \ket{a \oplus e_i}\ket{0^n}) = \frac{1}{\sqrt{2}}(\ket{a} + \ket{a \oplus e_i}) \otimes \ket{0^n}$$
	
	\noindent
	Let us denote $\ket{\mu_{i,a}} = (1/\sqrt{2})(\ket{a} + \ket{a \oplus e_i})$. Thus, $U_f^{\dagger}\ket{\Psi^f_{i, a}} = \ket{\mu_{i,a}} \otimes \ket{0^n}$
	
	\noindent
	We therefore have 
	
	\begin{align*}
		U_f^{\dagger} \Omega^f U_f &= \frac{1}{n} \sum_{i=1}^{n} \sum_{\substack{a \in \{0, 1\}\\a_i=0}^{n}}  \left(\ketbra{\mu_{i,a}} \otimes \ketbra{0^n}\right)\\
		& =  \left( \frac{1}{n} \sum_{i=1}^{n} \sum_{\substack{a \in \{0, 1\}\\a_i=0}^{n}} \ketbra{\mu_{i,a}}\right) \otimes \ketbra{0^n}
	\end{align*}
	
	\noindent
	Let $$M_i = \sum_{\substack{a \in \{0, 1\}\\a_i=0}^{n}} \ketbra{\mu_{i,a}} \text{ and } M = \frac{1}{n} \sum_{i=1}^{n} M_i$$
	
	\noindent
	Thus, $$U_f^{\dagger} \Omega^f U_f = M \otimes \ketbra{0^n}$$
	
	The eigenvalues of $\Omega^f$ and $U_f^{\dagger} \Omega^f U_f$ are the same. Also, the eigenvalues of $U_f^{\dagger} \Omega^f U_f$ are all possible combinations of products between an eigenvalue of $M$ and an eigenvalue of $\ketbra{0^n}$. Since the eigenvalues of $\ketbra{0^n}$ are trivially 1 with multiplicity 1 and 0 with multiplicity $2^n - 1$, the eigenvalues of $U_f^{\dagger} \Omega^f U_f$, and therefore by extension of $\Omega^f$, are the $2^n$ eigenvalues of $M$, and 0 with multiplicity $2^n(2^n - 1) = 4^n - 2^n$.
	
	We now need to calculate the eigenvalues of $M$. To do this, we will express $M$ in a form that is easier to analyze: Let $X_i \in U(\mathcal{H}_{n})$ be the unitary operation on $n$ qubits that applies an $X$ to the $i$-th qubit and does nothing to the other $n-1$. Then 
	$$M_i = \frac{I^{\otimes n}+X_i}{2}$$
	Indeed, by definition, $M_i$ is a sum of $\ketbra{\mu_{i,a}}$. Each $\ketbra{\mu_{i,a}}$ is a matrix filled with zeros, except for four positions where it contains $1/2$, namely at positions $(a,a), (a \oplus e_i, a \oplus e_i), (a, a \oplus e_i)$ and $(a \oplus e_i, a)$. The first two positions correspond to the diagonal, while the last two correspond to pairs whose two indices (in binary) differ by only one bit, at position $i$. The sum in the definition of $M_i$ covers all possible $a$ whose $i$-th bit is $0$ exactly once, so all entries of $M_i$ on the diagonal or at positions where the two indices differ only at the $i$-th bit are set to $1/2$, and all other entries of $M_i$ are 0. Also, $I$ contains 1s on its diagonal and zeros everywhere else, while $X_i$ contains 1s at all positions where the two indices differ only at the $i$-th bit and zeros everywhere else. It therefore follows that $M_i = \frac{I^{\otimes n}+X_i}{2}$. Thus,
	
	$$M = \frac{1}{n}\sum_{i=1}^{n} \frac{I^{\otimes n}+X_i}{2}$$
	
	\noindent
	Now, let $\ket{0}_X = \ket{+}$ and $\ket{1}_X = \ket{-}$. For $s \in \{0, 1\}^n$, let us define 
	
	$$\ket{s}_X = \bigotimes_{i = 1}^{n} \ket{s_i}_X$$
	
	\noindent
	To calculate the eigenvalues of $M$, we note that each of the $2^n$ vectors $\ket{s}_X$ is an eigenvector of $M$. Indeed, since $X\ket{+} = \ket{+}$ and $X\ket{-} = -\ket{-}$, we have $$X_i \ket{s}_X = (-1)^{s_i} \ket{s}_X$$
	
	\noindent
	and therefore
	\begin{align*}
		M\ket{s}_X &= \left(\frac{1}{n}\sum_{i=1}^{n} \frac{I^{\otimes n}+X_i}{2}\right)\ket{s}_X\\
		&= \frac{1}{2n} \left(\sum_{i=1}^{n} I^{\otimes n} \ket{s}_X + \sum_{i=1}^{n}X_i\ket{s}_X\right)\\
		&= \frac{1}{2n} \left(n\ket{s}_X + \sum_{i=1}^{n}(-1)^{s_i}\ket{s}_X\right)\\
		&= \frac{1}{2n} \left(n + \sum_{i=1}^{n}(-1)^{s_i}\right)\ket{s}_X
	\end{align*}
	
	\noindent
	Thus, each $\ket{s}_X$ is an eigenvector of $M$ with corresponding eigenvalue
	$$\lambda_s = \frac{1}{2n} \left(n + \sum_{i=1}^{n}(-1)^{s_i}\right)$$
	
	In the expression for $\lambda_s$, we note that the summation amounts to calculating the number of bits equal to $0$ in $s$ minus the number of bits equal to $1$ in $s$. Let $\wt(s)$ be the Hamming weight of $s$. We can therefore rewrite 
	
	\begin{align*}
		\lambda_s &= \frac{1}{2n}(n + \#\{i \;|\; s_i = 0\} - \#\{i \;|\; s_i = 1\})\\
		&= \frac{1}{2n}(n + (n-\wt(s)) - \wt(s))\\
		&= \frac{1}{2n}(2n - 2\wt(s))\\
		&= 1 - \frac{\wt(s)}{n}\\
	\end{align*}
	
	\noindent
	Since $\forall k \in \{0,...,n\} $ there are exactly $\binom{n}{k}$ strings $s$ for which $\wt(s) = k$, we therefore have that the eigenvalues of $M$ are $$1-\frac{k}{n} \text{ with multiplicity } \binom{n}{k} \text{ for } 0 \leq k \leq n$$
\end{proof}

From lemma \ref{lemma:EigenvaluesOmegaSimon}, we can say that the largest eigenvalue of $\Omega^f$ is $1$, and its second largest is $1 - \frac{1}{n}$. Thus, $\nu(\Omega^f) = 1 - (1 - \frac{1}{n}) = \frac{1}{n}$. We may now prove claim \ref{claim:SimonFidelity1} :

\begin{claim*}[Claim~\ref{claim:SimonFidelity1}]
	Let $N = 4n^3$ and $\rho_{j'}$ be the state kept by the verifier when he does not reject in protocol \ref{prot:verifSimon1}. Then, for every joint state of the $N+1$ systems provided by the prover for which the probability $p_{pass}$ of passing all tests is such that $p_{pass} \geq \frac{1}{n}$, we have $\bra{\Psi^f} \rho_{j'} \ket{\Psi^f} \geq 1 - \frac{1}{4n}$.
\end{claim*}
\begin{proof}
	Recall Theorem \ref{thm:ZhuHayashi}, which states that if we apply a strategy $\Omega$ $N$ times to verify a pure state $\ket{\Psi}$ and $p_{pass} \geq \delta, 0 < \delta \leq 1$, then the state $ \rho_{j'}$ kept by the verifier is such that
	$$\bra{\Psi} \rho_{j'} \ket{\Psi} \geq 1 - \frac{1-\delta}{N\nu(\Omega)\delta}$$
	where $\nu(\Omega)$ is the difference between the largest and second-largest eigenvalues of $\Omega$. Here, we have $N = 4n^3, \delta = 1/n$, and $\nu(\Omega^f) = 1 - (1 - 1/n) = 1/n$, and therefore  $$\bra{\Psi^f} \rho_{j'} \ket{\Psi^f} \geq 1 - \frac{1-\frac{1}{n}}{4n^3 \cdot \frac{1}{n} \cdot \frac{1}{n}} = 1 - \frac{n-1}{4n^2} \geq 1 - \frac{1}{4n}.$$
\end{proof}

We also claimed, for the proof of theorem \ref{thm:protSimonSoundness}, that we have a similar result when we do the pure state verification on $\ket{\Psi^f}^{\otimes n+1}$ using the test operator $(\Omega^f)^{\otimes n+1}$. This can be proven more formally: 

\begin{lemma}\label{thm:Simon2_fidelity}
	Let $N = 4n^3$ and $\rho_{j'}$ be the state of $2n \times (n+1)$ qubits block state that the verifier keeps when he does not reject in a pure state verification protocol for $\ket{\Psi^f}^{\otimes n+1}$ using the test operator $(\Omega^f)^{\otimes n+1}$, and let
	$\rho_{j',k} = \tr_{1,...,k-1,k+1,...,n+1}(\rho_{j'})$ for $1 \leq k \leq n+1$. Then, for every joint state of the $N+1$ blocks provided by the prover for which the probability $p_{pass}$ of passing all tests is such that $p_{pass} \geq \frac{1}{n}$, we have  $\bra{\Psi^f} \rho_{j',k} \ket{\Psi^f} \geq 1 - \frac{1}{4n}$ for all $k \in \{1,...,n+1\}$.
\end{lemma}
\begin{proof}
	Similar to the proof of claim \ref{claim:SimonFidelity1}, we will use theorem \ref{thm:ZhuHayashi}. First, we can bound the fidelity between the entire block $\rho_{j'}$ and $\left(\ketbra{\Psi^f}\right)^{\otimes n+1}$. The eigenvalues of $\left({\Omega^f}\right)^{\otimes n+1}$ are all possible combinations of products of $n+1$ eigenvalues of $\Omega^f$. Naturally, the largest eigenvalue of $\left({\Omega^f}\right)^{\otimes n+1}$ is $1^{n+1} = 1$, and its second largest is $1^{n} \cdot (1-\frac{1}{n}) = 1-\frac{1}{n}$. Using $N = 4n^3$ tests $\left({\Omega^f}\right)^{\otimes n+1}$, we have the same parameters as before: $N = 4n^3, \delta = 1/n$, and $\nu(\left({\Omega^f}\right)^{\otimes n+1}) = 1 - (1 - 1/n) = 1/n$. Thus, $$\bra{\Psi^f}^{\otimes n+1} \rho_{j'} \ket{\Psi^f}^{\otimes n+1} \geq 1 - \frac{1}{4n}.$$
	
	Now that we have a lower bound on the fidelity of block $\rho_{j'}$, all that remains is to look at the $n+1$ registers of $2n$ qubits that make up this block.  By the monotonicity of fidelity under CPTP maps, we have $$\bra{\Psi^f} \rho_{j',k} \ket{\Psi^f} \geq \bra{\Psi^f}^{\otimes n+1} \rho_{j'} \ket{\Psi^f}^{\otimes n+1} \geq 1 - \frac{1}{4n}$$
	
\end{proof}

\subsection{Proof of claim \ref{claim:probaSimonFidelite}}

To prove claim \ref{claim:probaSimonFidelite}, we will first prove a weaker version, where we assume that the state $\rho$ is a pure state. We will then generalize this result for mixed states.
\begin{lemma}\label{lemma:ProbaSimonGamma}
	Let $\ket{\Gamma}$ be a pure state of $2n$ qubits such that $\left|\braket{\Gamma | \Psi^f}\right|^2 = p$. Let $z \in \{0, 1\}^n$ be the result of measuring the first $n$ qubits of $\ket{\Gamma}$ in the diagonal basis. Then $$\Pr[z \cdot s = 0] \geq p$$  
\end{lemma}

\begin{proof}[]
	First, let us decompose our measurement in the diagonal basis as an $(H^{\otimes n} \otimes I^{\otimes n})$ followed by a measurement in the computational basis. Let $\ket{\hat{\Gamma}} = (H^{\otimes n} \otimes I^{\otimes n})\ket{\Gamma}$ and $\ket{\hat{\Psi}^f} = (H^{\otimes n} \otimes I^{\otimes n})\ket{\Psi^f}$.

	Since the scalar product is preserved under unitary transformations, we have $$\left|\braket{\hat{\Gamma} | \hat{\Psi}^f}\right|^2 = \left| \braket{\Gamma | \Psi^f} \right|^2 = p$$
	
	\noindent
	We may rewrite $\ket{\hat{\Gamma}} = \sqrt{p}\ket{\hat{\Psi}^f}$ + $\sqrt{1-p}\ket{\hat{\Phi}}$, where $\ket{\hat{\Phi}}$ is such that $\braket{\hat{\Psi}^f|\hat{\Phi}} = 0$
	
	\noindent
	Let us also rewrite our states as follows: 
	$$\ket{\hat{\Psi}^f} =  \sum_{x\in \{0, 1\}^{2n}} \alpha_x\ket{x}, \;\;\;\; \ket{\hat{\Phi}} =  \sum_{x\in \{0, 1\}^{2n}} \beta_x\ket{x}, \;\;\;\; \ket{\hat{\Gamma}} =  \sum_{x\in \{0, 1\}^{2n}} \gamma_x\ket{x}$$ 
	
	\noindent
	Let $X = \{x \in \{0, 1\}^{2n} \;|\; \alpha_x \neq 0\}$, so $\ket{\hat{\Psi}^f} = \sum_{x\in X} \alpha_x \ket{x}$ and $\sum_{x\in X} | \alpha_x |^2 = 1$. By the orthogonality of $\ket{\hat{\Psi}^f}$ and $\ket{\hat{\Phi}}$, we have $$\sum_{x\in \{0, 1\}^{2n}} \alpha_x^{*} \beta_x = \sum_{x\in \{0, 1\}^{2n}} \alpha_x \beta_x^{*} = 0$$
	and since $\forall x \notin X, \alpha_x = 0$, then $$\sum_{x\in X} \alpha_x^{*} \beta_x = \sum_{x\in X} \alpha_x \beta_x^{*} = 0$$
	
	By the definition of $\ket{\Psi^f}$ and Simon's algorithm, we know that the probability of obtaining a $z \in \{0, 1\}^n$ such that $z \cdot s = 0$ by measuring the first $n$ qubits of $\ket{\Psi^f}$ in the diagonal basis is 1. Thus, we have that $\forall x \in X$, $(x_1 ... x_n)\cdot s = 0$. We will now evaluate the probability of obtaining $x \in X$ by measuring the first $2n$ qubits of $\ket{\hat{\Gamma}}$ in the computational basis. Although Simon's algorithm does not measure the last $n$ qubits, we will measure them here to simplify the proof. We will therefore seek to evaluate $\sum_{x \in X} |\gamma_x|^2$. Note that this sum does not generally correspond to the probability of having $(x_1 ... x_n)\cdot s = 0$. This is because there can also be $x \notin X$ such that $(x_1 ... x_n)\cdot s = 0$ ($X$ only contains those whose last $n$ qubits correspond to the image of $f$). Thus, the probability that the result of measuring only the first $n$ qubits is such that $(x_1 ... x_n)\cdot s = 0$ is actually greater than or equal to that of measuring an $x \in X$, which we will evaluate here. 
	
	\noindent
	By the definition of $\ket{\hat{\Gamma}}$, we have that $\forall x \in \{0, 1\}^{2n}$, the amplitude $\gamma_x = \alpha_x \sqrt{p} + \beta_x \sqrt{1-p}$. Thus 
	
	\begin{align*}
		\sum_{x\in X}|\gamma_x|^2 = \sum_{x\in X} \gamma_x \gamma_x^* 
		&= \sum_{x\in X} \left( \alpha_x\sqrt{p}+\beta_x\sqrt{1-p} \right)\left( \alpha^*_x\sqrt{p}+\beta_x^*\sqrt{1-p} \right) \\
		&= \sum_{x\in X} \left( p|\alpha_x|^2 + \sqrt{p(1-p)}\left(\alpha_x\beta_x^* + \alpha_x^*\beta_x\right) + (1-p)|\beta_x|^2\right)\\
		&= p\sum_{x\in X} |\alpha_x|^2 + \sqrt{p(1-p)}\sum_{x\in X}\left(\alpha_x\beta_x^* + \alpha_x^*\beta_x\right) + (1-p)\sum_{x\in X}|\beta_x|^2
	\end{align*}
	
	\noindent
	Since $\sum_{x\in X} | \alpha_x |^2 = 1$ and $\sum_{x\in X} \alpha_x^{*} \beta_x = \sum_{x\in X} \alpha_x \beta_x^{*} = 0$, we therefore have $\sum_{x\in X} |\gamma_x|^2 = p + (1-p)\sum_{x\in X}|\beta_x|^2 \geq p $. 
	
	Thus, by naming $z \in \{0, 1\}^n$ the result of measuring the first $n$ qubits of $\ket{\Gamma}$ in the diagonal basis, we have $$\Pr[z \cdot s = 0] \geq \sum_{x\in X}|\gamma_x|^2 \geq p$$  
\end{proof}

We now generalize this result by replacing $\ket{\Gamma}$ with a mixed state, and the square of the norm of the scalar product with fidelity. This gives us claim \ref{claim:probaSimonFidelite}:

\begin{claim*}[Claim~\ref{claim:probaSimonFidelite}]
	Let $\rho$ be a state of $2n$ qubits such that $\bra{\Psi^f}\rho\ket{\Psi^f} = p$. Let $z \in \{0, 1\}^n$ be the measurement result of the first $n$ qubits of $\rho$ in the diagonal basis. Then $\Pr[z \cdot s = 0] \geq p$
\end{claim*}
\begin{proof}
	First, let us consider the spectral decomposition of $\rho$
	$$\rho = \sum_{i} \lambda_i \ketbra{\psi_i}$$ where $\lambda_i \in \mathbb{R}^{\geq 0}$ and $\sum_{i} \lambda_i$ = 1. Viewing $\rho$ as a statistical mixture of pure states $\ket{\psi_i}$ with probabilities $\lambda_i$, we can rewrite the probability of measuring a $z \in \{0, 1\}^n$ such that $z \cdot s = 0$ from $\rho$ as the weighted sum over $\lambda_i$ of measuring a $z \in \{0, 1\}^n$ such that $z \cdot s = 0$ from $\ket{\psi_i}$: 
	\begin{align*}
		\Pr[\text{measure } z \text{ such that } z \cdot s = 0 \text{ from } \rho] &= \\ \sum_{i}\lambda_i\Pr[\text{measure } z \text{ such that } z \cdot s = 0 \text{ from } \ket{\psi_i}] &
	\end{align*}
	
	\noindent
	By lemma \ref{lemma:ProbaSimonGamma}, we have that
	$$\Pr[\text{measure } z \text{ such that } z \cdot s = 0 \text{ from } \ket{\psi_i}] \geq \left|\braket{\psi_i | \Psi^f}\right|^2$$
	
	\noindent
	Putting it all together, we have 
	\begin{align*}
		\Pr[\text{measure } z \text{ such that } z \cdot s = 0 \text{ from } \rho] &\geq
		\sum_{i}\lambda_i\left|\braket{\psi_i | \Psi^f}\right|^2 \\
		&= \sum_{i} \lambda_i \braket{\Psi^f | \psi_i} \braket{\psi_i | \Psi^f}\\
		&= \bra{\Psi^f} \left(\sum_{i} \lambda_i \ketbra{\psi_i} \right) \ket{\Psi^f}\\
		&= \bra{\Psi^f}\rho\ket{\Psi^f}\\
		&= p
	\end{align*} 
\end{proof}

\section{Proofs of claims \ref{claim:probaAlgoForrelation2}, \ref{claim:fidelityForrelation} and \ref{claim:probaFidelityForrelation}}\label{sec:appendixProofForrelation}

\subsection{Proof of claim \ref{claim:probaAlgoForrelation2}}

\begin{claim*}[Claim~\ref{claim:probaAlgoForrelation2}]
	The measurement in the diagonal basis made at the end of the circuit in Figure \ref{fig:Forrelation_circuit2} gives $\ket{+}$ with probability $$\frac{1+\Phi_{f,g}}{2}$$
\end{claim*}

\begin{proof}
	Recall that the circuit of figure \ref{fig:Forrelation_circuit2} produces, before measurement in the diagonal basis, the state $$\ket{\hat{\Psi}^{f,g}} = \frac{1}{\sqrt{2}}\left(\ket{0}\ket{\Psi^f} + \ket{1}\ket{\hat{\Psi}^g}\right)$$

	\noindent
	Let $P_+$ be the projector $$P_+ = \ketbra{+} \otimes I^{\otimes n},$$ then the probability of obtaining $\ket{+}$ when we measure the first qubit of $\ket{\hat{\Psi}_{f,g}}$ in the diagonal basis is 
	\begin{align}
		\bra{\hat{\Psi}^{f,g}} P_+ \ket{\hat{\Psi}^{f,g}} &= \frac{1}{2}\left(\bra{0}\bra{\Psi^f} + \bra{1}\bra{\hat{\Psi}^g}\right) \left(\ketbra{+} \otimes I^{\otimes n}\right) \left(\ket{0}\ket{\Psi^f} + \ket{1}\ket{\hat{\Psi}^g}\right) \\
		&= \frac{1}{2}\left(\bra{0}\bra{\Psi^f} + \bra{1}\bra{\hat{\Psi}^g}\right) \left(\ket{+}\braket{+|0}\ket{\Psi^f} + \ket{+}\braket{+|1}\ket{\hat{\Psi}^g}\right) \\
		&= \frac{1}{2}\bigl( \braket{0|+}\braket{+|0}\braket{\Psi^f | \Psi^f} + \braket{0|+}\braket{+|1}\braket{\Psi^f | \hat{\Psi}^g} \label{eq:Forr1} \\
		& \qquad+ \braket{1|+}\braket{+|0}\braket{\hat{\Psi}^g | \Psi^f} + \braket{1|+}\braket{+|1}\braket{\hat{\Psi}^g | \hat{\Psi}^g}  \bigr) \notag \\
		&= \frac{1}{2}\left(1 + \frac{1}{2}\left(  \braket{\Psi^f | \hat{\Psi}^g} + \braket{\hat{\Psi}^g | \Psi^f} \right)  \right) \label{eq:Forr2}\\
		&= \frac{1 + \Re(\braket{\Psi^f | \hat{\Psi}^g})}{2}
	\end{align}
	
	\noindent
	Where the transition from line (\ref{eq:Forr1}) to line (\ref{eq:Forr2}) stems from the fact that  $$\braket{0|+} = \braket{+|0} = \braket{1|+} = \braket{+|1} = \frac{1}{\sqrt{2}} \quad \text{ and } \quad \braket{\Psi^f | \Psi^f} = \braket{\hat{\Psi}^g | \hat{\Psi}^g} = 1  $$ and where $\Re$ denotes the real part. All that remains is to calculate $\braket{\Psi^f | \hat{\Psi}^g}$: 
	
	\begin{align}
		\braket{\Psi^f | \hat{\Psi}^g} &= \left(\frac{1}{\sqrt{2^n}}\sum_{x \in \{0, 1\} ^n} f(x)\bra{x} \right) \left(\frac{1}{2^n}\sum_{y \in \{0, 1\}^n}\sum_{z \in \{0, 1\}^n} g(y)(-1)^{y \cdot z}\ket{z}\right)\\
		&= \frac{1}{2^{3n/2}} \sum_{x \in \{0, 1\}^n} \sum_{y \in \{0, 1\}^n}  \sum_{z \in \{0, 1\}^n} f(x)(-1)^{y\cdot z} g(y) \braket{x|z} \label{eq:Forr3}\\
		&= \frac{1}{2^{3n/2}} \sum_{x \in \{0, 1\}^n}  \sum_{y \in \{0, 1\}^n} f(x)(-1)^{y\cdot x} g(y) \label{eq:Forr4}\\
		&= \Phi_{f,g}
	\end{align}
	
	Where the transition from line (\ref{eq:Forr3}) to line (\ref{eq:Forr4}) comes from the fact that all $\braket{x|z}$ are $0$ when $x \neq z$, and are $1$ when $x = z$. Since $\Phi_{f,g} \in \mathbb{R}$, the circuit in Figure \ref{fig:Forrelation_circuit2} therefore measures $\ket{+}$ with probability $$\frac{1+\Phi_{f,g}}{2}$$
\end{proof}

\subsection{Proof of claim \ref{claim:fidelityForrelation}}
We first prove the following lemma, to find the eigenvalues of $\Omega^{f,g}$: 
\begin{lemma}[Eigenvalues of $\Omega^{f,g}$]
	The eigenvalues of $\Omega^{f,g}$ are:
	$$1-\frac{k}{n+1}, \textit{ with multiplicity } \binom{n+1}{k} \text{ for } 0 \leq k \leq n+1$$
\end{lemma}
\begin{proof}
	The proof of this lemma will be quite similar to that of lemma \ref{lemma:EigenvaluesOmegaSimon}. To calculate the eigenvalues of $\Omega^{f,g}$, we will reduce $\Omega^{f,g}$ to a simpler matrix, independent of $f$ and $g$. To do this, we apply $U_{f,g}^{\dagger}$ to $\Omega^{f,g}$:
	
	$$U_{f,g}^{\dagger} \Omega^{f,g} U_{f,g} = \frac{1}{n+1} \sum_{i=1}^{n+1} U_{f,g}^{\dagger} E_{i}^{f,g} U_{f,g} = \frac{1}{n+1} \sum_{i=1}^{n+1} \sum_{x' \in \{0, 1\}^n} U_{f,g}^{\dagger}\ketbra{\Psi^{f,g}_{i,x'}}U_{f,g}$$
	
	\noindent
	By the definition of $\ket{\Psi^{f,g}_{i,x'}}$, it follows that 
	$$
	U_{f,g}^{\dagger} \ket{\Psi^{f,g}_{i,x'}} = 
	\begin{cases}
		\frac{1}{\sqrt{2}}\left(\ket{0}\ket{a} + \ket{1}\ket{a}\right) & \text{if } i = 1 \\
		\frac{1}{\sqrt{2}} \left(\ket{0}\ket{a} + \ket{0}\ket{a \oplus e_{i-1}}\right) & \text{if } i > 1 \text{ and } x_1 = 0\\
		\frac{1}{\sqrt{2}} \left(\ket{1}\ket{a} + \ket{1}\ket{a \oplus e_{i-1}}\right) & \text{if } i > 1 \text{ and } x_1 = 1\\
	\end{cases}
	$$
	
	\noindent
	Let us denote $\ket{\mu_{i,s}} = (1/\sqrt{2})(\ket{s} + \ket{s \oplus e'_i})$, where $1 \leq i \leq n+1, s \in \{0, 1\}^{n+1}$ and $e'_i \in \{0, 1\} ^{n+1}$ is the string of $n+1$ bits such that all its bits are 0 except the $i$-th (we distinguish between $e_i$ and $e'_i$ because $e_i$ are defined over $n$ bits). Thus, we can see that 
	$$
	U_{f,g}^{\dagger} \ket{\Psi^{f,g}_{i,x'=x_1...x_{i-1}x_{i+1}...x_{n+1}}} =
	\begin{cases}
		\ket{\mu_{1,0a}} = \ket{\mu_{1,0x_2...x_{n+1}}} & \text{if } i = 1 \\
		\ket{\mu_{i,0a}} = \ket{\mu_{i,x_1..x_{i-1}0x_{i+1}...x_{n+1}}} & \text{if } i > 1 \text{ and } x_1 = 0\\
		\ket{\mu_{i,1a}} = \ket{\mu_{i,x_1..x_{i-1}0x_{i+1}...x_{n+1}}} & \text{if } i > 1 \text{ and } x_1 = 1\\
	\end{cases}
	$$
	
	\noindent
	We therefore have 
	
	\begin{align*}
		U_{f,g}^{\dagger} \Omega^{f,g} U_{f,g} &= \frac{1}{n+1} \sum_{i=1}^{n+1} \sum_{\substack{s \in \{0, 1\}^{n+1}\\s_i=0}} \ketbra{\mu_{i,s}}
	\end{align*}
	
	\noindent
	Let $$M_i = \sum_{\substack{s \in \{0, 1\}^{n+1}\\s_i=0}} \ketbra{\mu_{i,s}} \text{ and } M = \frac{1}{n+1} \sum_{i=1}^{n+1} M_i$$
	
	\noindent
	Thus, $$U_{f,g}^{\dagger} \Omega^{f,g} U_{f,g} = M$$
	
	The eigenvalues of $\Omega^{f,g}$ and $U_{f,g}^{\dagger} \Omega^{f,g} U_{f,g}$ are the same. We are therefore looking for the eigenvalues of $M$. Note that this $M$ is exactly the same as the one in lemma \ref{lemma:EigenvaluesOmegaSimon}, but where we replace $n$ with $n+1$. Thus, the rest of the proof is essentially identical, and we conclude that the eigenvalues of $M$, and by extension those of $\Omega^{f,g}$, are 
	$$1-\frac{k}{n+1}, \textit{ with multiplicity } \binom{n+1}{k} \text{ for } 0 \leq k \leq n+1$$
	
\end{proof}

Using the previous lemma, we may now prove claim \ref{claim:fidelityForrelation}:

\begin{claim*}[Claim~\ref{claim:fidelityForrelation}]
	Let $N = (n+1)^4$ and $\rho_{j'}$ be the state kept by the verifier when he does not reject  in the verification protocol of section \ref{sec:verifForrelation}. Then, for every joint state of the $N+1$ systems provided by the prover for which the probability $p_{pass}$ of passing all tests is such that $p_{pass}\geq \frac{1}{n}$, we have $\bra{\Psi^{f,g}} \rho_{j'} \ket{\Psi^{f,g}} \geq 1 - \frac{1}{n^2}$.
\end{claim*}
\begin{proof}
	Recall theorem \ref{thm:ZhuHayashi}, which states that if we apply a strategy $\Omega$ $N$ times to verify a pure state $\ket{\Psi}$ and $p_{pass} \geq \delta, 0 < \delta \leq 1$, then the state $ \rho_{j'}$ kept by the verifier is such that
	$$\bra{\Psi} \rho_{j'} \ket{\Psi} \geq 1 - \frac{1-\delta}{N\nu(\Omega)\delta}$$
	where $\nu(\Omega)$ is the difference between the largest and second-largest eigenvalues of $\Omega$. Here, we have $N = (n+1)^4, \delta = 1/n$, and $\nu(\Omega^{f,g}) = 1 - (1 - 1/(n+1)) = 1/(n+1)$, and therefore $$\bra{\Psi^{f,g}} \rho_{j'} \ket{\Psi^{f,g}} \geq 1 - \frac{1-\frac{1}{n}}{(n+1)^4 \cdot \frac{1}{n+1} \cdot \frac{1}{n}} = 1 - \frac{n-1}{(n+1)^3} \geq 1 - \frac{1}{n^2}.$$
\end{proof}

\subsection{Proof of claim \ref{claim:probaFidelityForrelation}}

\begin{claim*}[Claim~\ref{claim:probaFidelityForrelation}]
	Let $\rho_{j'}$ be such that $\bra{\Psi^{f,g}} \rho_{j'} \ket{\Psi^{f,g}} \geq 1 - \frac{1}{n^2}$. Then, the probability that the verifier measures a $\ket{+}$ when he continues the circuit in Figure \ref{fig:Forrelation_circuit2} is bounded as follows:
	$$\Pr[\mathcal{V} \text{ measures } \ket{+} \text{ from } \rho_{j'}] \leq \frac{1+\Phi_{f,g}}{2} + \frac{1}{\poly(n)} $$
\end{claim*}
\begin{proof}
	We know $$\bra{\Psi^{f,g}} \rho_{j'} \ket{\Psi^{f,g}} \geq 1 - \frac{1}{n^2}. $$ Since fidelity is invariant under unitary transformations, this implies that the fidelity remains the same after applying the controlled $H$: $$\bra{\hat{\Psi}^{f,g}} \hat{\rho}_{j'} \ket{\hat{\Psi}^{f,g}} \geq 1 - \frac{1}{n^2}.$$ Let $\sigma = \ketbra{\hat{\Psi}^{f,g}}$. By Fuchs-van de Graaf inequalities, we can say that
	\begin{equation}
		D(\hat{\rho}_{j'}, \sigma) \leq \sqrt{1 - F(\hat{\rho}_{j'}, \sigma)} \leq \sqrt{1-\left(1 - \frac{1}{n^2}\right)} = \frac{1}{n} \label{eq:ForrProba1}
	\end{equation}
	
	\noindent
	By properties of the trace distance, we can say that 
	\begin{align}
		D(\hat{\rho}_{j'}, \sigma) & \geq \abs{\tr(P_+(\hat{\rho}_{j'} - \sigma))}\\
		&= \abs{\tr(P_+\hat{\rho}_{j'}) - \tr(P_+\sigma)} \label{eq:ForrProba2}\\
		&= \abs{\tr(P_+\hat{\rho}_{j'}) - \frac{1+\Phi_{f,g}}{2}}\label{eq:ForrProba3}
	\end{align}
	
	\noindent
	where the transition from line (\ref{eq:ForrProba2}) to line (\ref{eq:ForrProba3}) comes from claim \ref{claim:probaAlgoForrelation2}. By combining line (\ref{eq:ForrProba1}) with line (\ref{eq:ForrProba3}), we have:
	$$\abs{\tr(P_+\hat{\rho}_{j'}) - \frac{1+\Phi_{f,g}}{2}} \leq \frac{1}{n}$$
	and therefore
	$$\frac{1+\Phi_{f,g}}{2} - \frac{1}{n} \leq \tr(P_+\hat{\rho}_{j'}) \leq \frac{1+\Phi_{f,g}}{2} + \frac{1}{n}$$
\end{proof}

\end{document}